\documentclass[reprint, superscriptaddress, nofootinbib, amsmath, amssymb, aps, prl, floatfix]{revtex4-2}

\usepackage[T1]{fontenc}
\usepackage{mathtools}
\usepackage{lineno}
\usepackage{orcidlink}
\hypersetup{colorlinks=true}
\usepackage{color,units,xcolor}
\usepackage{appendix}
\usepackage{graphicx}
\usepackage{dcolumn}
\usepackage{bm}
\usepackage{braket}
\usepackage{aas_macros}
\usepackage{booktabs}
\usepackage{listings}

\usepackage{hyperref}
\hypersetup{
 colorlinks=true,
 linktoc=all,
 linkcolor=blue,
 citecolor=blue,
 urlcolor=blue}

\begin{document} 

\title[main title]{
Gravitational-wave reconstruction of quark-matter equation of state
}

\author{Anirudh S. Nemmani}
\email{anemmani@camk.edu.pl}
\affiliation{Nicolaus Copernicus Astronomical Center, Polish Academy of Sciences, 00-716 Warsaw, Poland}
\author{J. Leszek Zdunik}
\email{jlz@camk.edu.pl}
\affiliation{Nicolaus Copernicus Astronomical Center, Polish Academy of Sciences, 00-716 Warsaw, Poland}
\author{Micha{\l} Bejger}
\email{bejger@camk.edu.pl}
\affiliation{Nicolaus Copernicus Astronomical Center, Polish Academy of Sciences, 00-716 Warsaw, Poland}
\affiliation{INFN Sezione di Ferrara, Via Saragat 1, 44122 Ferrara, Italy}

\begin{abstract}
Detections of gravitational-wave inspirals can be used to reconstruct the equation of state of self-bound quark stars. Measured masses and tidal deformabilities of sub-solar-mass quark stars, which are nearly incompressible, constrain mainly the density, while those of high-mass configurations constrain the quark-matter sound speed. We use symbolic regression to relate the inspiral GW observables to the equation of state parameters (with RMS relative errors below 0.5\% over the fitted parameter range), and employ Bayesian parameter inference to show that both the LIGO-Virgo-KAGRA network at projected O5 sensitivity and third-generation Einstein Telescope-Cosmic Explorer network constrain the quark-matter equation of state if both low- (sub-solar-mass) and high-mass (near maximum mass) quark-star binaries are observed. A pair of such events also provides a consistency test of the self-bound quark-star hypothesis, which we demonstrate for a nucleonic equation of state.
\end{abstract}

\maketitle 

\textit{\textbf{Introduction.}---} Determining the equation of state (EOS) of matter above nuclear density is a central problem in compact-star physics. If strange quark matter (QM) is the true ground state of strongly interacting matter \citep{Witten84,FarhiJaffe1984}, compact stars made entirely of self-bound QM may exist \citep{Alcock1986,Haensel1986}. Unlike neutron stars (NSs), quark stars (QSs) have a finite, large density at zero pressure, directly reflecting QM microphysics.

Gravitational-wave (GW) inspirals probe compact-star structure through tidal deformability~\citep{FlanaganHinderer2008,Hinderer2008,Hinderer2010}; however, the most informative measurement so far, the GW170817 event~\citep{GW170817}, did not exclude the QM hypothesis~\citep{Zhou2018,Lourenco2021,Li2021,Miao2021,Zastrow2025}. A sub-solar-mass (SSM) binary event with non-zero tidal deformability would strongly suggest a QM origin: standard stellar evolution does not produce such low-mass NSs, while self-bound QSs can in principle exist at arbitrarily low masses. The prospect of detecting SSM binaries has motivated research with current and future detectors~\citep{Abbott2019_subsolar,NitzWang2021_O3a,Abbott2022_subsolar_O3a,Abbott2023_subsolar_O3b,NitzWang2022_O3,Phukon2021,Chia2024_Love,Prunier2024,Kacanja2026_O4a,Abac2026_subsolar_O4a,Crescimbeni2024,CrescimbeniFPR2024,Crescimbeni2025,Valletta2026}.

Here we show that GW inspiral events can be used to reconstruct the underlying QM microphysics within a versatile two-parameter linear QM EOS approximation~\citep{Zdunik2000}. The feasibility of reconstruction depends on the component masses. SSM QSs are similar to incompressible stars: their tidal deformabilities depend only weakly on the QM sound speed and, combined with mass measurements, constrain mainly the zero-pressure (surface) density. Near the maximum-mass ($M_{\rm max}$) end of the sequence, $M_{\rm max}$ and minimum tidal deformability $\Lambda_{\rm min}$ depend sensitively on the sound speed. Low- and high-mass QS detections therefore play complementary roles, and together determine the two parameters of the linear QM EOS. We derive the results from scaling relation properties of hydrostatic solutions for QSs, and compact analytic fits connecting the EOS parameters to QS masses and tidal deformabilities, with the use of symbolic regression (SR) for analytical expression discovery~\citep{Koza1992,Schmidt2009,Makke2024,pysr-paper}. This work provides a direct route to reconstructing the microphysics of QM EOS from future GW observations.
\vskip 4pt 
\textit{\textbf{Quark matter EOS and scaling.}---} We consider the linear parametrisation of QM EOS~\citep{Zdunik2000}, 
\begin{equation}
    p=a(\rho-\rho_s)c^2,
    \label{eq:EOS}
\end{equation}
where $p$ and $\rho$ denote the pressure and mass-energy density, $a=v_s^2/c^2$ is the (constant) sound-speed parameter and $\rho_s$ is the density at zero pressure (QS surface density). This parametrisation provides a widely used approximation to strange QM in bag-model descriptions~\citep{Chodos:1974je,FarhiJaffe1984,Haensel1986}, capturing the two microphysical parameters most relevant for the global structure of QSs.

For an EOS characterised by a pair $(a,\rho_s)$, the stellar mass $M$, radius $R$, compactness $C=GM/(Rc^2)$, and tidal deformability $\Lambda$ are obtained by solving the TOV equations~\citep{1939PhRv...55..364T,1939PhRv...55..374O}, supplemented by the equation for the static quadrupolar tidal response~\citep{1911spge.book.....L,FlanaganHinderer2008,Hinderer2008,Damour2009,Postnikov2010,2017PhRvD..95h3014V} with relevant surface density jump matching conditions; more details in the Supplemental Material (SM). 

\begin{figure}[t]
\centering
\includegraphics[width=\columnwidth]{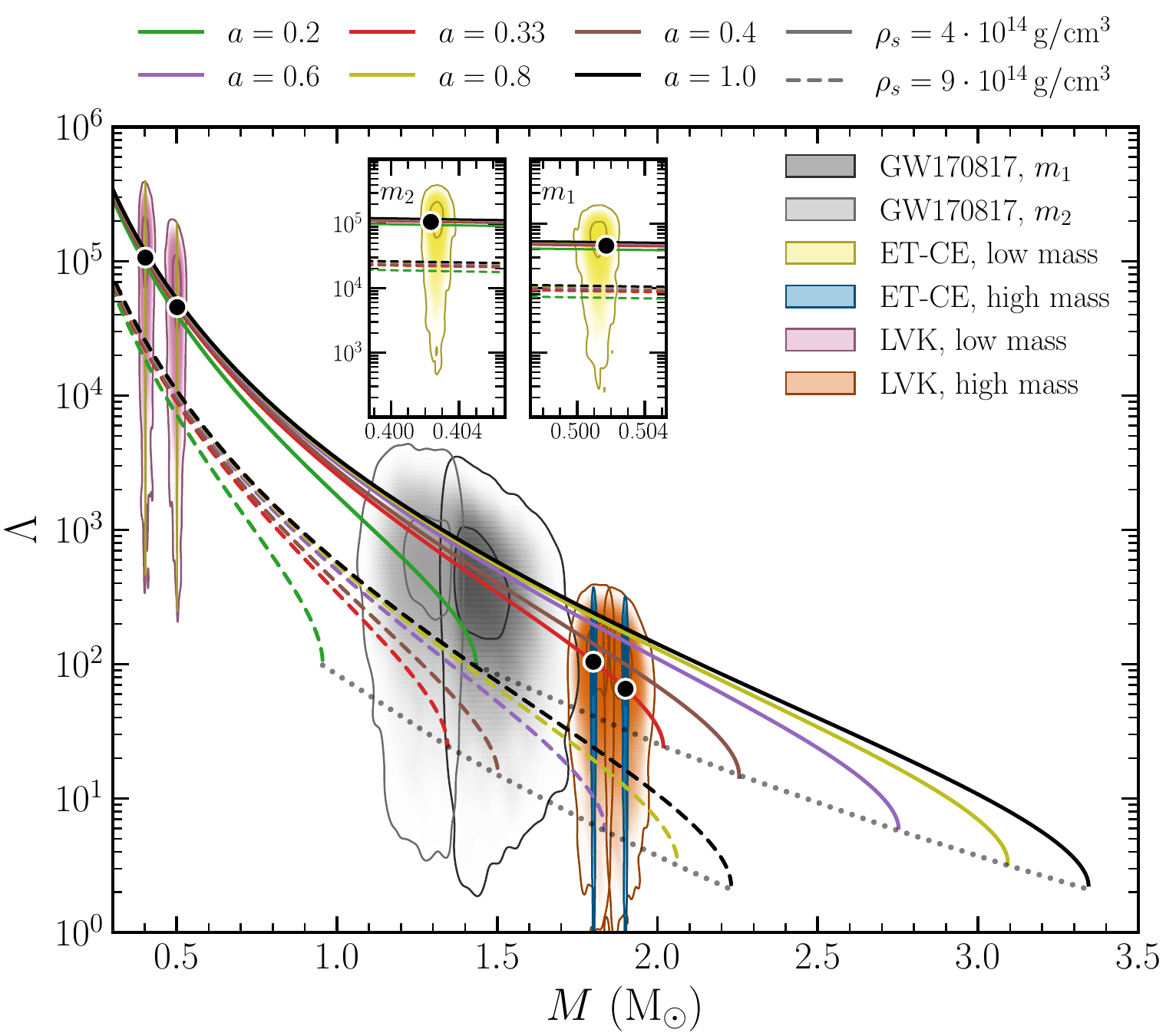}
\caption{Tidal deformability $\Lambda$ as a function of mass $M$ for selected EOSs (Eq.~\ref{eq:EOS}). Solid curves denote the fiducial density $\rho_s=4\cdot10^{14}\,\mathrm{g/cm^3}$ and dashed curves 
$\rho_s=9\cdot10^{14}\,\mathrm{g/cm^3}$; curves with the same $a$ are
related by rescaling the mass axis by $(\rho_s/\rho_s')^{1/2}$. Dotted lines
connect the maximum-mass configurations $(M_{\max},\Lambda_{\min})$, see  Eqs.~\eqref{eq:lambda_min} and \eqref{eq:mmax-a}. Shaded regions show posterior densities within $3\sigma$ for the simulated GW signals (see text) and, for comparison, for GW170817~\citep{GW170817} with low-spin priors; contour lines mark the $1\sigma$ and $3\sigma$ levels. Black dots mark the injected $M_{1,2}$ and $\Lambda_{1,2}$.}
\label{fig:LMobs}
\end{figure}

Because $\rho_s$ is the only dimensional parameter in Eq.~\eqref{eq:EOS}, global QS properties scale exactly with $\rho_s$~\citep{Witten84,Haensel1986,2017PhRvD..95h3014V}. Labelling the stellar sequence by the dimensionless central parameter $x_c=p_c/(\rho_c c^2)$, one finds that for fixed $a$ and two values $\rho_s$ and $\rho_s'$, the following relations hold: $M'(x_c)=M(x_c)(\rho_s/\rho_s')^{1/2}$ and $R'(x_c) = R(x_c)(\rho_s/\rho_s')^{1/2}$, while naturally $C'(x_c)=C(x_c)$, but also $\Lambda'(x_c)=\Lambda(x_c)$. For fixed $a$, changing $\rho_s$ shifts the $\Lambda(M)$ relation along the mass axis without changing its shape, as shown in Fig.~\ref{fig:LMobs}; for detailed derivations, see the SM. 

This scaling emphasises the distinct importance of the two EOS parameters in the EOS-GW inference. The parameter $\rho_s$ sets the overall mass scale of QSs, while $a$ controls the dimensionless structure of the sequence and, in particular, the behaviour near the $M_{\rm max}$ configuration. As we show below, this implies that low-mass QS observations mainly determine $\rho_s$, whereas the high-mass QSs additionally constrain the parameter $a$, determining the dense-matter sound speed. 
\vskip 18pt
\textit{\textbf{Low-mass QSs as probes of the surface density.}---} For $x_c \lesssim 0.1$, corresponding to $M \lesssim 1\,M_\odot$ for $\rho_s = 4\cdot10^{14}\,\mathrm{g/cm}^3$, and for a given $\rho_s$, $M(x_c; a)$ weakly depends on the parameter $a$, but can be well-approximated by the constant-density model with $\rho_s$~\citep{Misner1973}: 
\begin{equation}
    M \approx M_{\rm inc} =\beta \left(1-\left(\frac{1+x_c}{1+3x_c}\right)^2\right)^{3/2}\,M_\odot\,.
    \label{eq:minc}
\end{equation}
where $\beta=\left(3c^6/(32\pi\rho_sG^3 M_\odot^2)\right)^{1/2}$. Likewise, for small $x_c$, $\Lambda(x_c; a)$ depends quasi-universally on $x_c$ while being manifestly independent of $\rho_s$, and approximately independent of the parameter $a$:     
\begin{equation} 
    \log_{10}\Lambda \approx (\log_{10}\Lambda)_{0} \equiv -5\bar{x} - 6\log_{10}2\,, 
    \label{eq:lambda-xc}
\end{equation} 
where $\bar{x}\equiv\log_{10}x_c$, as expected for incompressible matter stars~\citep{2015PhRvD..91d4017C} in the limit of small $x_c$ (or $C\to 0$);  Fig.~\ref{fig:fits-lambda-x} in the SM compares it with the full range of $\Lambda$ values. 

\textit{\textbf{High-mass QSs as probes of the sound speed.}---} For $x_c \gtrsim 0.1$ the discrepancy between constant-density stars and QSs based on Eq.~\eqref{eq:EOS} EOS becomes non-negligible. QS mass in this regime is approximately  
\begin{equation}
    M(x_c; a, \rho_s)\approx M_{\rm{inc}}(x_c; \rho_s) - \Delta M(x_c; a, \rho_s)\,,
    \label{eq:mass_approx}
\end{equation}
with $M_{\rm inc}$ given by Eq.~\eqref{eq:minc}, and   
\begin{equation}
    \Delta M(x_c; a, \rho_s) \simeq 1.4 \cdot 10^{-3}{\rho^{-1/2}_{s,15}}\times\left(13x_c\right)^{\eta(a)}\,M_\odot\,,
    \label{eq:delta-M}
\end{equation}
with $\eta(a)\simeq 2.5\left({2a}/{(a+1)}\right)^{-0.75}$;  see Fig.~\ref{fig:fits-mass-x} in the SM. From Eqs.~\eqref{eq:minc} and \eqref{eq:delta-M} it is evident that since $M_{\rm inc}$ and $\Delta M$ are proportional to $\rho_s^{-1/2}$, it may be factored out. 

\begin{figure}[t]
    \centering
    \includegraphics[width=0.95\columnwidth]{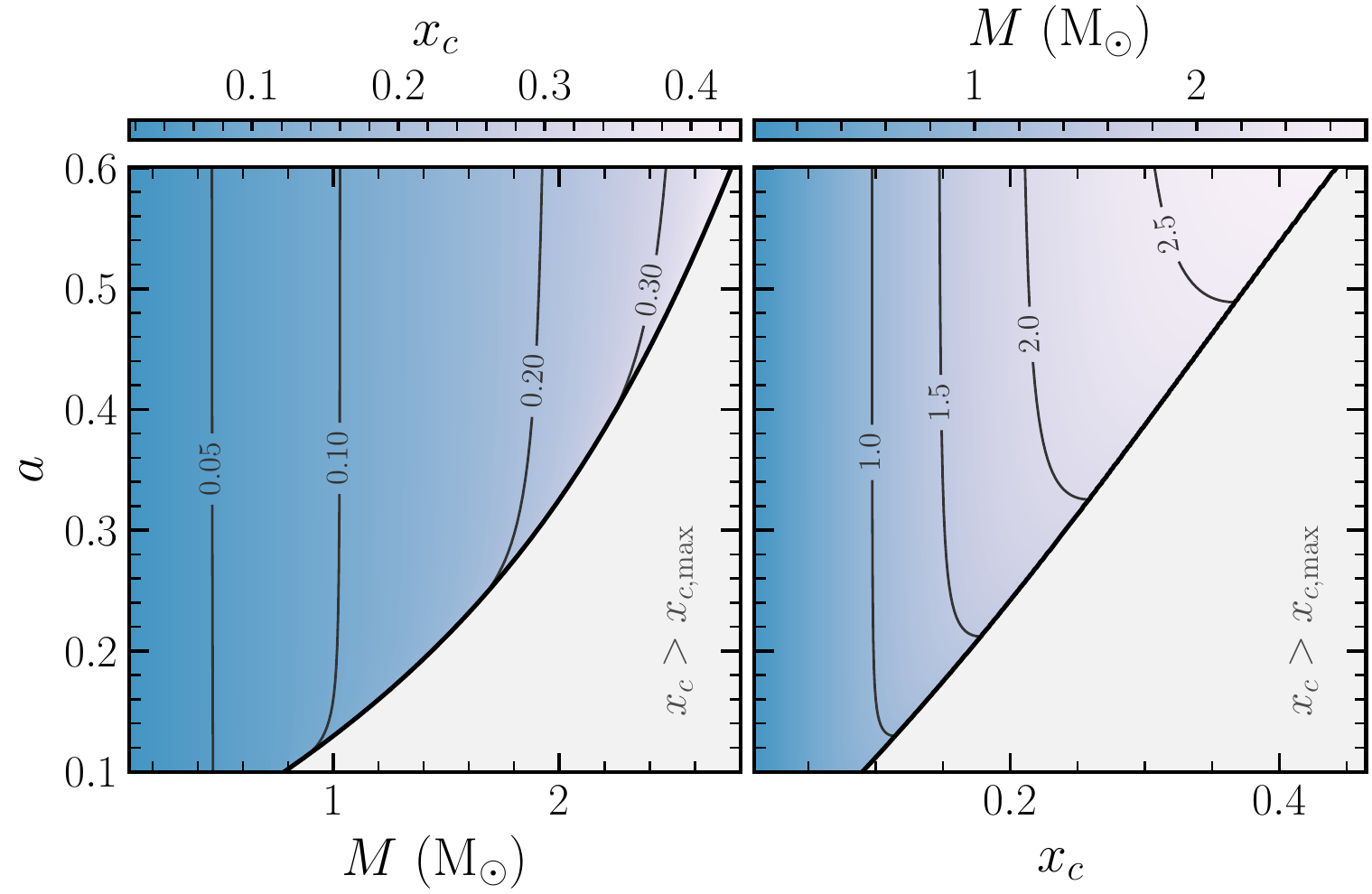}
    \vskip 3pt
    \includegraphics[width=0.95\columnwidth]{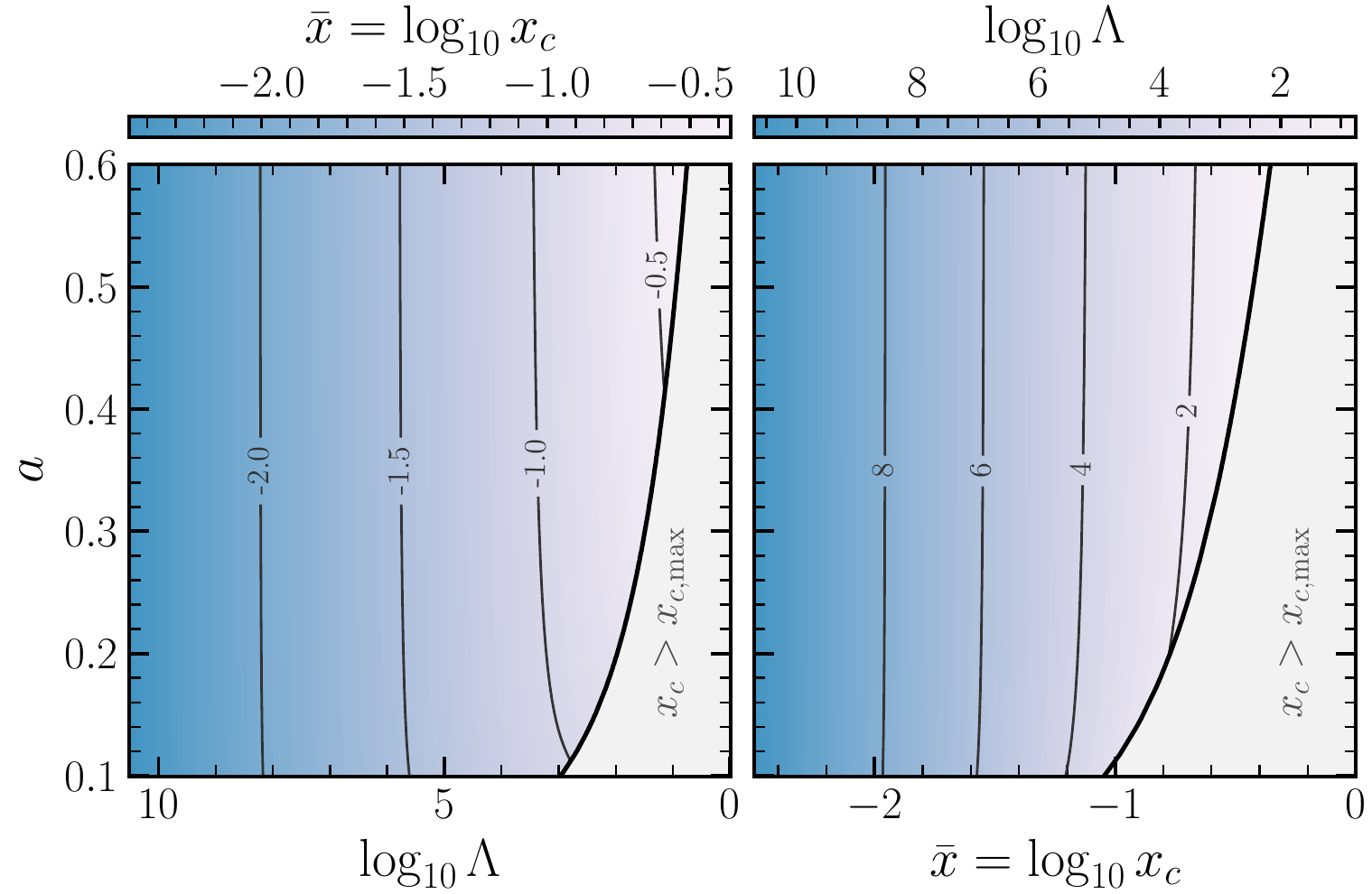}
    \caption{\textit{Top row}: Relation between $M$, $x_c$ and the parameter $a$ for $\rho_s = 4 \cdot 10^{14}\,\text{g/cm}^3$, with constant $x_c$ contours (top left) and constant $M$ contours (top right). \textit{Bottom row}: Relation between $\log_{10}\Lambda$, $\bar{x}$ and the parameter $a$, with constant $\bar{x}$ contours (bottom left) and constant $\log_{10}\Lambda$ contours (bottom right). At large tidal deformability (small masses, approximately incompressible matter solution), $x_c$ remains nearly constant over a wide range of $a$.  Regions of unstable configurations $x_c > x_{\mathrm{c,max}}$ (Eq.~\ref{eq:xcmax}) are excluded.}
\label{fig:iso-x-lambda-mass}
\end{figure}

The maximum mass $M_{\rm max}$ is reached at the minimum value of $\Lambda$, $\Lambda_{\rm min} \equiv \Lambda(M_{\rm max})$, and its value does not depend on $\rho_s$, as seen in Fig.~\ref{fig:LMobs} by comparing solid and dashed curves with the same parameter $a$. The $\Lambda_{{\rm min}}(a)$ relation is well approximated by   
\begin{equation}
    \Lambda_{{\rm min}} \approx 2.1 \left(\frac{2a}{a+1}\right)^{-3.5}\,.
    \label{eq:lambda_min}
\end{equation}
with $M_{\rm max}(a,\rho_s)$~\citep{Haensel2007}, 
\begin{equation}
    M_{\rm max}\approx 2.12 \left(\frac{2a}{a+1}\right)^{2/3} \rho_{s,15}^{-1/2}\, M_\odot\,.
    \label{eq:mmax-a}
\end{equation}
Observationally, a lower $\Lambda_{\rm min}$ indicates a higher $a$: along the sequence described by Eqs.~\eqref{eq:lambda_min} and \eqref{eq:mmax-a}, $\Lambda_{\rm min}$ decreases as $M_{\rm max}$ increases, at fixed $\rho_s$. The maximum value of $x_{\mathrm{c,max}} \equiv x_c(M_{\rm max})$, reached at the maximum mass configuration, may be fitted to the TOV results based on Eq.~\eqref{eq:EOS} EOS as  
\begin{equation}
    x_{\mathrm{c,max}}\approx 0.67a^{5/6}.
    \label{eq:xcmax}
\end{equation} 
In the following we employ an SR implementation, \texttt{PySR}~\citep{pysr-paper}, to relate the EOS parameters, internal parameters, and macroscopic GW observables beyond the above-mentioned approximations. Using TOV solutions for the EOS of Eq.~\eqref{eq:EOS} for $a\in(0.1, 0.6)$ and $x_c\in(0,x_{c,max})$, the SR search yields the symbolic expressions for $M(x_c;a)$ and $\Lambda(x_c;a)$ with RMS relative errors below $0.1\%$ and maximum
relative errors below $0.6\%$ with respect to the TOV solutions in the training range, and below $\approx 2\%$ when extrapolated to the wider range of $a$ and $\rho_s$ of dataset B (see SM for details): 
\begin{align}
  M &= M_{\mathrm{inc}}\Bigl(1 - \frac{x_c}{a}
       \Bigl(x_c\,g_M(x_c;a) - \mu_1\Bigr)\Bigr),
  \label{eq:mass_sr_template}\\
  \log_{10}\Lambda &= (\log_{10}\Lambda)_{0}
       + \left(\lambda_0 + \frac{\lambda_1}{a}\right)x_c
  \nonumber\\
  &+ x_c^2\,g_\Lambda(x_c;a).
  \label{eq:lambda_sr_template}
\end{align}
where the values of the coefficients $\mu_1$, $\lambda_0$, $\lambda_1$, and  functions $g_M(x_c;a)$ and $g_\Lambda(x_c;a)$ are described in detail in the SM, together with accompanying technical discussion on the training data and the SR procedure. Figures~\ref{fig:fits-mass-x} and \ref{fig:fits-lambda-x} demonstrate accuracy of the fits in comparison with the ground-truth values and the approximations of Eqs.~\eqref{eq:lambda-xc}-\eqref{eq:delta-M}, while Fig.~\ref{fig:iso-x-lambda-mass} visualizes the relations between the GW observables, $M$ and $\Lambda$, and intrinsic EOS parameters, $x_c$ and $a$, for a selected $\rho_s$ value.  

\textit{\textbf{Results and discussion.}---}The scaling relations and fits above suggest a simple inference strategy. The components of a low-mass binary are nearly incompressible: their tidal deformabilities, measured through $\tilde\Lambda$, constrain the central parameters of both stars on a common sequence, and the masses then fix the density scale through $M{\propto}\rho_s^{-1/2}$, with only a weak dependence on $a$ through the compressibility term $\lambda_1x_c/a$ in Eq.~\eqref{eq:lambda_sr_template}. Near the maximum mass, $M_{\rm max}\sqrt{\rho_s}$ and $\Lambda_{\rm min}$ depend sensitively on $a$ (Eqs.~\ref{eq:lambda_min} and \ref{eq:mmax-a}), so a massive binary constrains the stiffness; the requirement $M_{\rm max}>\max(M_1,M_2)$ bounds $a$ from below. Since effectively only one tidal combination, $\tilde\Lambda$, is measured per event, each binary constrains a band in the $(a,\rho_s)$ plane; the intersection of the bands from low- and high-mass events determines both parameters, while bands without a common point would disfavour the QS hypothesis.

We simulate two QS binaries with a QM EOS with $(a,\rho_s)=(0.33,\,4\cdot10^{14}\,{\rm g/cm^{3}})$: a low-mass binary with $(M_1,M_2)\simeq(0.5,0.4)\,M_\odot$ and $(\Lambda_1,\Lambda_2)\simeq(4.55\cdot10^{4}, 1.07\cdot10^{5})$, and a high-mass one with $(M_1,M_2)\simeq(1.9,1.8)\,M_\odot$ and $(\Lambda_1,\Lambda_2)\simeq(65.55,104.15)$; all masses are given in the source frame (exact values in the SM). We consider two detector networks: the projected O5 network of LIGO Hanford, LIGO Livingston, LIGO India~\citep{adv_ligo,LIGO_India}, Virgo~\citep{adv_virgo} and KAGRA~\citep{kagra}, hereafter LVK, and a next-generation network consisting of the Einstein Telescope (ET)~\citep{einstein_telescope} and Cosmic Explorer (CE)~\citep{cosmic_explorer}, hereafter ET-CE. The compact binary coalescence (CBC) signals are injected into Gaussian noise at redshift $z=0.05$, with sky positions chosen to maximise each network's sensitivity at $t_{\mathrm{GPS}}=1955786400.0\,\mathrm{s}$. We generate and recover the signals using the \texttt{IMRPhenomPv2\_\allowbreak NRTidalv2} waveform model~\citep{Dietrich2019} with zero spins, fixing the extrinsic parameters, including the redshift, to their injected values.

To recover the signals, we use the Bayesian parameter estimation (PE) pipeline \texttt{bilby\_pipe}~\citep{bilby_pipe_paper,bilby_paper, bilby_doi} with relative-binning likelihood~\citep{relbin_bilby,relbin_cornish,relbin_zackay}. 
From the GW posteriors we infer $(a,\rho_s)$, together with the central parameters $x_{c,1}$ and $x_{c,2}$ of the two stars, using dynamic nested sampling~\citep{Higson2019} as implemented in \texttt{dynesty}~\citep{Speagle2020}. For each sample, Eqs.~\eqref{eq:mass_sr_template} and~\eqref{eq:lambda_sr_template} give the masses and tidal deformabilities of both stars, which we convert, at the
injected redshift, to the detector-frame chirp mass $\mathcal{M}_c$, the mass ratio $q$, and the tidal parameters $\tilde\Lambda$ and $\delta\tilde\Lambda$.

The likelihood of each sample is the GW posterior density at these values, estimated with a Gaussian kernel density estimate (KDE), divided by the GW prior density. We use flat priors on $a\in[0.1,0.6]$ and on $\log_{10}[\rho_s/(\mathrm{g\,cm^{-3}})]\in[11,17]$, and flat priors on the central parameters of both stars, $x_c\in[0.001,0.1]$ for the low-mass event and $x_c\in[0.001,0.5]$ for the high-mass event. Unstable configurations, $\partial M/\partial x_c < 0$ ($x_c > x_{\mathrm{c,max}}$), are not used. Since $\mathcal{M}_c$ is measured very precisely, we sample $\mathcal{M}_c$ instead of $\rho_s$ and obtain $\rho_s$ from the exact scaling $\mathcal{M}_c\propto\rho_s^{-1/2}$. The Jacobian $|\partial\log_{10}\rho_s/\partial\mathcal{M}_c|=2/(\mathcal{M}_c\ln 10)$ keeps the prior on $\log_{10}\rho_s$ flat.

We first analyse the low-mass event and then use its posterior on $(a,\rho_s)$, again approximated with a KDE, as the prior for the high-mass event. Up to the KDE approximation, this is equivalent to analysing both events together; we refer to it as the joint analysis. For comparison, we also analyse the high-mass event independently, with the flat priors on $(a,\rho_s)$ given above.

\begin{figure}[t]
    \centering
    \includegraphics[width=\columnwidth]{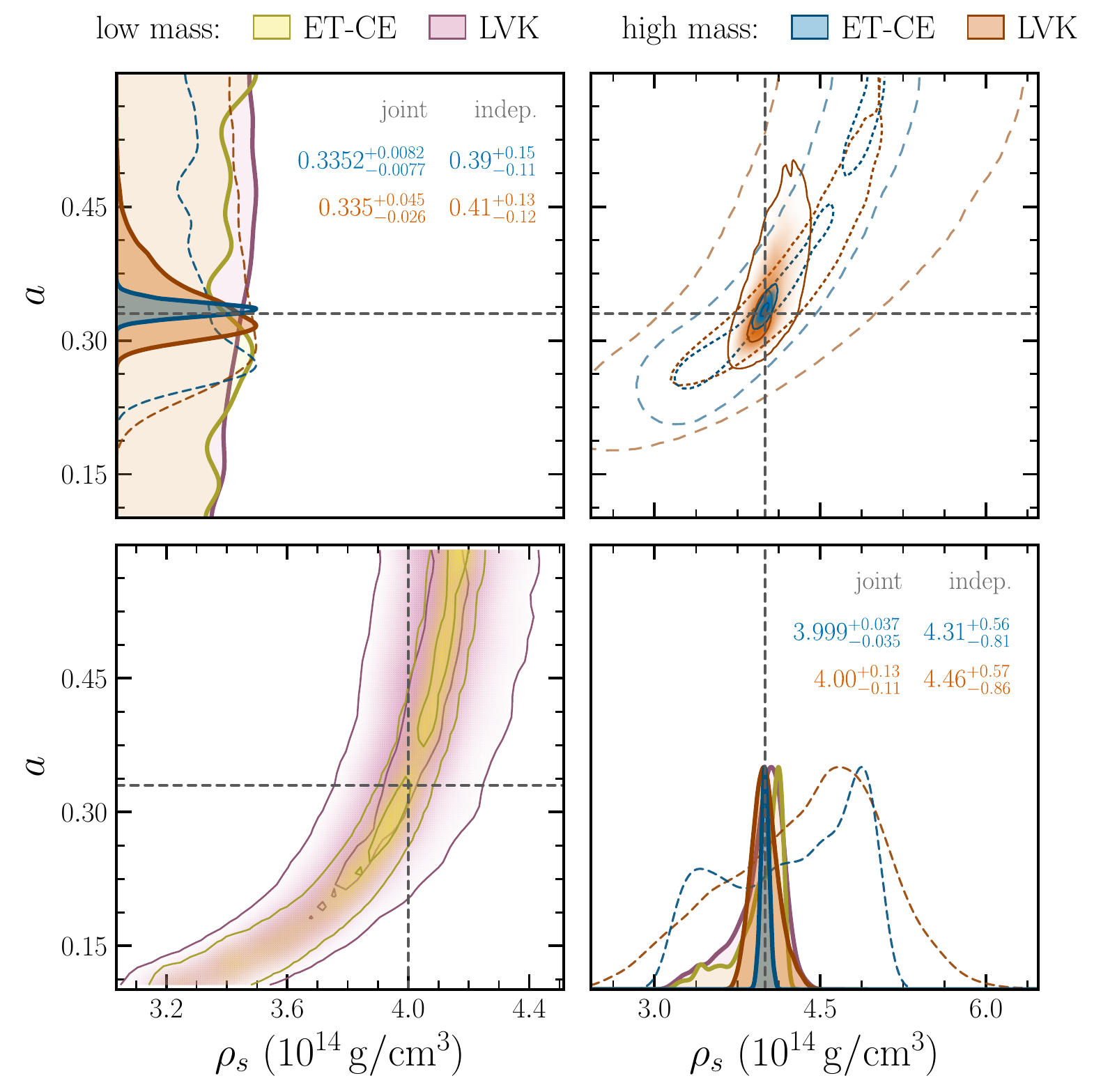}
    \caption{The lower triangle (top left and bottom panels) shows recovery of EOS parameters from low-mass CBC injection in the ET-CE and LVK detectors, and the upper triangle (bottom right and top panels) shows recovery from high-mass CBC injection. Filled-in density contours denote the low-mass and joint posterior, whereas dotted/dashed contours denote $1\sigma, 3\sigma$ contours for the independent high-mass posterior. Dashed black horizontal and vertical lines mark the injected EOS parameters. Top left panel contains median values for the $a$ parameter, with $1\sigma$ errors, for posteriors obtained from joint and independent analyses for the ET-CE (blue) and LVK (orange) networks. Bottom right panel contains the same for the $\rho_s$ parameter.}
    \label{fig:rho-a-contour}
\end{figure}

Figure~\ref{fig:rho-a-contour} shows the results for the QS EOS injections. Each event alone constrains a band in the $(a,\rho_s)$ plane. The low-mass band is effectively independent of $a$, with $\rho_s\simeq(4.0$--$4.1)\cdot10^{14}\,{\rm g/cm^3}$, with a bend towards lower $\rho_s$ only for the softest EOSs (for $a\lesssim 0.3$). The high-mass band is strongly inclined, with $\rho_s$ increasing with $a$, and is bounded from below by the requirement $M_{\rm max}\geq M_1$. Alone, the high-mass event constrains neither parameter well: $a=0.39^{+0.15}_{-0.11}$ for ET-CE, limited by the prior range. The two independently-analysed posteriors intersect at the injected values, and the joint analysis recovers $a=0.335^{+0.008}_{-0.008}$ and $\rho_s=3.999\pm0.04\cdot10^{14}\,{\rm g/cm^3}$ for ET-CE, i.e., a precision of about $2\%$ and $1\%$, and $a=0.335^{+0.045}_{-0.026}$ and $\rho_s=(4.00^{+0.13}_{-0.11})\cdot10^{14}\,{\rm g/cm^3}$ for LVK. The LVK errors are roughly 3 times larger in $a$ and $\rho_s$, due to weaker constraints on chirp mass $\mathcal{M}_c$ and $\tilde\Lambda$ (see Figs.~\ref{fig:low-mass-pe} and~\ref{fig:high-mass-pe} in the SM). Both networks recover the injected EOS parameters within $1\sigma$, and the joint posterior lies within the overlap of the independent ones, as expected for a consistent pair of events.
As a consistency test of the self-bound QS hypothesis, we repeat the analysis for binaries with the same masses but with the tidal deformabilities of the nucleonic SLy4 EOS~\citep{2001A&A...380..151D}: $(\Lambda_1, \Lambda_2)\simeq(7.31\cdot10^4, 2.05\cdot10^5)$ and $(\Lambda_1, \Lambda_2)\simeq(23.61, 42.51)$ for low- and high-mass binaries, respectively. Each event alone is still fitted by some linear QM EOS, but the two solutions are incompatible: the low-mass binary yields $\rho_s\simeq3\cdot10^{14}\,{\rm g/cm^3}$, whereas the high-mass binary recovers $\rho_s=6.1^{+0.5}_{-0.6}$ ($6.4^{+1.1}_{-1.2}$)$\cdot10^{14}\,{\rm g/cm^3}$ and $a\gtrsim0.4$ for ET-CE (LVK). The independent posteriors are separated by ${\sim5}\sigma$ (${\sim3}\sigma$) in $\rho_s$ alone. If a common QS EOS is nevertheless enforced, the result yields $a=0.2499\pm0.0008$ and $\rho_s=3.227\pm0.014\cdot10^{14}\,{\rm g/cm^3}$ for ET-CE, located at the stability limit of the high-mass star, but inconsistent with the corresponding LVK result ($a\approx0.225$ and $\rho_s\approx2.85\cdot10^{14}\,\mathrm{g/cm}^3$). A joint analysis alone returns a precise but spurious QM EOS, therefore comparing independent analyses of low-and high-mass events is essential to test the QS hypothesis itself. An alternative visualisation of the inconsistency of the QM EOS in the case of SLy4 EOS GW events is presented in the SM; see Figs.~\ref{fig:sly4_check} and \ref{fig:lambda_mass_sly4_qs}. 
\begin{figure}[t]
    \centering
    \includegraphics[width=\columnwidth]{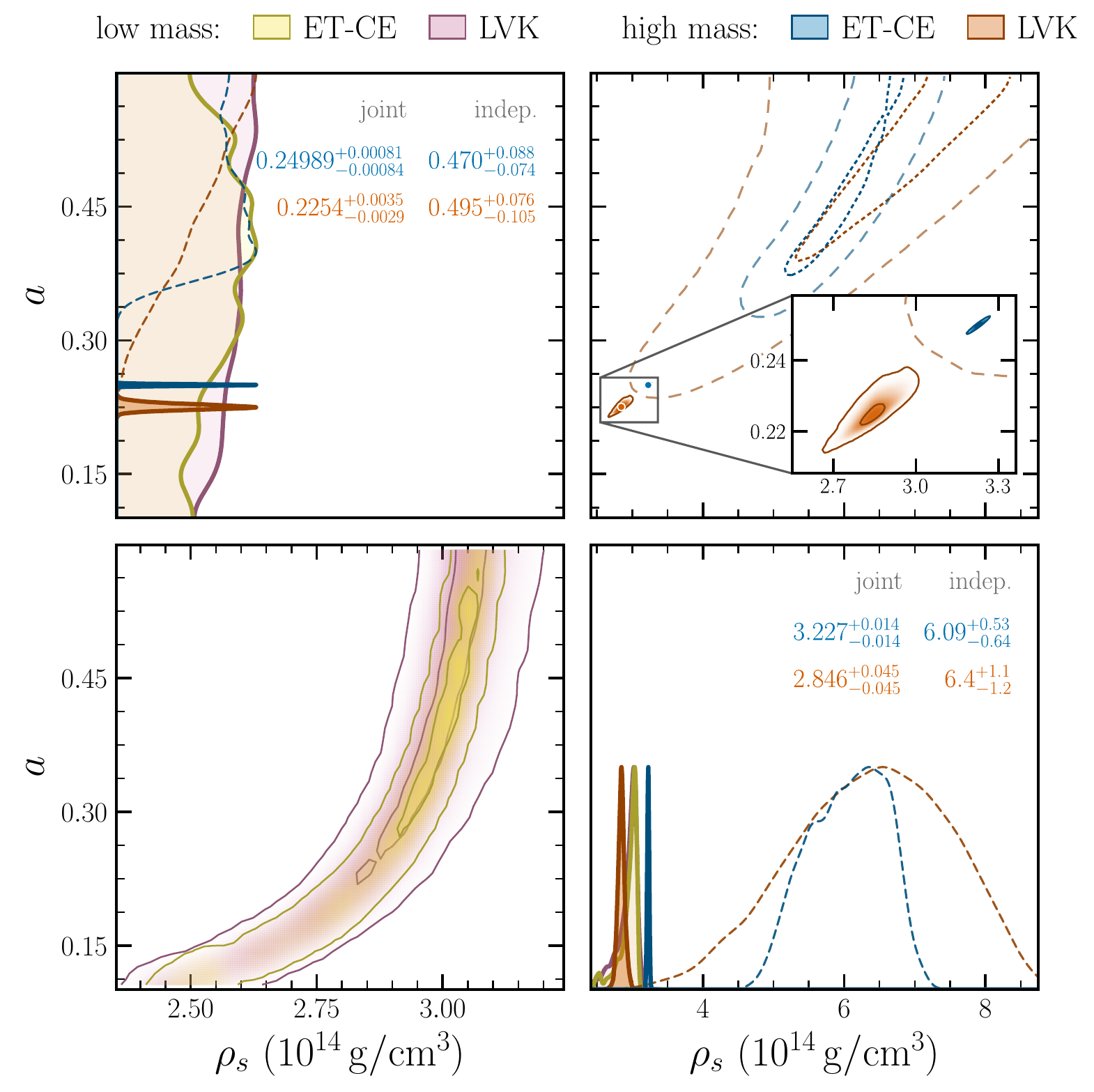}
    \caption{SLy4 EOS injection for low- and high-mass binaries with masses as in the QS injections. Notation as in Fig.~\ref{fig:rho-a-contour}.}
    \label{fig:rho-a-contour-sly}
\end{figure}

Our analysis assumes that all observed compact stars share a single EOS. In the two-families scenario~\citep{Drago2014,Drago2016_1,Drago2016_2}, nucleonic NSs and QSs coexist, the latter populating the high-mass end; events inconsistent with a common $(a,\rho_s)$ would then point to a mixed population, and population-level analyses will be needed to separate the two cases.

We have considered bare QSs. A nuclear crust adds negligible mass, and although its relative thickness grows towards low masses, leaves $\Lambda$ essentially unchanged: the low-density crust contributes negligibly to the induced quadrupole moment, so the larger radius is compensated by a smaller Love number $k_2$~\citep{Postnikov2010,Perot2020}. The $\rho_s$ constraint from SSM stars is therefore crust-insensitive. Electromagnetic counterparts to binary mergers may offer independent discrimination in distinguishing low-mass QSs with crust from low-mass NSs, as QS binaries are not expected to produce the same neutron-rich ejecta and kilonova signatures as NS binaries~\citep{Bauswein2009}.

Because $\Lambda$ is redshift-independent while the measured masses are $(1+z)M$, and the QS sequence is invariant under the rescaling $M{\propto}\rho_s^{-1/2}$, the redshifted $\rho_{s, {\rm det}}$ inferred from detector-frame masses is $\rho_s(1+z)^{-2}$. Neglecting the redshift therefore underestimates $\rho_s$ and overestimates $M_{\max}$; at $z = 0.05$, the inferred $\rho_s$ would be $9.3\%$ lower, about eight times the $1.1\%$ statistical error we find for ET-CE, so converting to the source frame is essential. In our injections $z$ is fixed to its true value, so the quoted errors include no redshift uncertainty. In a real observation, an uncertainty $\delta z$ propagates as $\delta\rho_s/\rho_s = 2\,\delta z/(1+z)$, which at $z = 0.05$ stays below the statistical error as long as $z$ is known to better than about $12\%$. Tidal effects break the mass-redshift degeneracy only if the EOS is known~\citep{Messenger2012}; for QSs this would require prior knowledge of $\rho_s$ itself. The redshift of a QS binary must therefore come from the luminosity distance and an assumed cosmology, or from an EM counterpart or host galaxy. Joint inference of $z$ and $\rho_s$, in particular for distant low-mass events accessible to next-generation detectors, would constitute an important follow-up study. 

Since the same waveform model is used for injection and recovery, the error estimates are statistical. For the SSM binaries at SNR~$\gtrsim100$, the dynamical and higher-order tidal terms absent from current models become measurable, and neglecting them biases $\tilde\Lambda$ by $\approx10\%$ \cite{Valletta2026}. Through $\Lambda\propto M^{-10/3}\rho_s^{-5/3}$, $\rho_s$ is biased by $\approx5\%$, i.e. above the ET-CE statistical error; more precise waveforms will be needed.

Finally, we believe that the strategy in which low-mass systems constrain a density scale and high-mass ones constrain the stiffness (speed of sound) is not specific to QSs, and an analogous approach could be explored for nucleonic EOSs.

\vskip 5pt
\textit{{Acknowledgements.}---}The authors thank Val{\'e}ria Carvalho, Tim Dietrich, and Pawan Gupta for their helpful comments. This work was partially supported by the Polish National Science Centre (NCN) through grants no. 2021/43/B/ST9/01714 and 2023/49/B/ST9/02777, and by the Nicolaus Copernicus Astronomical Center of the Polish Academy of Sciences (CAMK PAN) through computing resources. 

\vskip 5pt 
\textit{{Data Availability.}---}The input data, data for plots and the trained model are available at \url{https://github.com/anirudh-nemmani/SymQuark}. 

\bibliographystyle{apsrev4-2}
\bibliography{ref}

\newpage 
\section{Supplemental material} 

\subsection{TOV results scaling and \texorpdfstring{$\Lambda$}{Lambda}--\texorpdfstring{$\rho_s$}{rho\_s} independence\label{appendix:lambda-scaling}}

The linear EOS of Eq.~\eqref{eq:EOS} can be written in the dimensionless form
\begin{equation}
\widetilde{\rho}=\rho/\rho_{\rm s}\,, \quad \widetilde{p}=p/(\rho_{\rm s}c^2) =
a(\widetilde{\rho}-1)\,.
\label{eq:scaling-LL.EOS.tilde}
\end{equation}
To rewrite the TOV equations of the stellar structure in a dimensionless form, we introduce  convenient units of length and mass,
\begin{equation}
r_0=c/\sqrt{G\rho_{\rm s}}\,,\quad r=r_0\widetilde{r}\,,\quad m=\rho_{\rm s}r_0^3 \widetilde{m}\,.
\label{eq:scaling-r0}
\end{equation}
The dimensionless form of the TOV equations reads then
\begin{eqnarray}
\frac{{\rm d}\widetilde{\rho}}{{\rm d}\widetilde{r}}&=&
-\frac{\widetilde{m}}{a\widetilde{r}^2}
\frac{(1+a)\widetilde{\rho}-a}{1 -2\widetilde{m}/\widetilde{r}}
\left(1+ 4\pi\widetilde{r}^3 a\frac{\widetilde{\rho}-1}{\widetilde{m}}
\right)~,\cr\cr
\frac{{\rm d}\widetilde{m}}{{\rm d}\widetilde{r}}&=&4\pi \widetilde{r}^2
\widetilde{\rho}\,.
\label{eq:scaling-TOV.dim-less}
\end{eqnarray}
The dimensionless equation for the function $y$ reads
\begin{equation}
	\widetilde{r}\frac{{\rm d}y}{{\rm d}\widetilde{r}}+ y^2(\widetilde{r})+F(\widetilde{r}) y +G(\widetilde{r})=0\,,
\label{eq:scaling-y0.dim-less}
\end{equation}
with functions $F$ and $G$ given by
\begin{eqnarray}
	F(\widetilde{r})&=&
	\frac{1-4\pi  \widetilde{r}^2 \left((1-a)\widetilde{\rho}+a \right)}
    {1 -2\widetilde{m}/\widetilde{r}}\,,\\
	G(\widetilde{r})&=&\frac{4\pi \widetilde{r}^2}{1 -2\widetilde{m}/\widetilde{r}}\left(5\widetilde{\rho}+9a(\widetilde{\rho}-1)+\frac{(a+1)\widetilde{\rho}-a}{a}\right)\nonumber\\
    &-&\frac{6}{1 -2\widetilde{m}/\widetilde{r}}-4\left[\frac{\widetilde{m}/\widetilde{r}+4\pi  \widetilde{r}^2 a(\widetilde{\rho}-1 )}{(1-2\widetilde{m}/\widetilde{r})}\right]^2\,.
	\label{eq:scaling-y.dim-less}
\end{eqnarray}
The boundary conditions for the Eqs.~\eqref{eq:scaling-TOV.dim-less}-\eqref{eq:scaling-y.dim-less} are:
\begin{eqnarray}
    \widetilde{\rho}(\widetilde{r}=0)=\widetilde{\rho}_c\,,&\quad&\widetilde{m}(\widetilde{r}=0)=0\,,\nonumber\\ 
    y(\widetilde{r}=0)=2\,,&\quad&\widetilde{p}(\widetilde{R})=0\,.
\end{eqnarray}
The jump of $y$ at the surface of the star is given by
\begin{equation}
	\Delta y (\widetilde{R}) = -{4\pi \widetilde{R}^3}/{\widetilde{M}}.
    \label{eq:scaling-dy}
\end{equation}
Consequently, the values of $\widetilde{m}$, $\widetilde{r}$ and $y$ at the surface depend only on the parameter $a=v^2_s$ (in the units of $c^2$) and $\tilde{\rho}_c$. Mass $M$ and stellar radius $R$ scale as $\rho_s^{-1/2}$
\begin{equation}
    M=\frac{c^3}{G^{3/2} \sqrt{\rho_s}}\widetilde{M}\,,\quad R=\frac{c}{G^{1/2}\sqrt{\rho_s}}\widetilde{R}\,.
\end{equation}
The Love number $k_2$ is a function of $C=GM/Rc^2$ and $y(R)$, hence $k_2$ and the tidal deformability $\Lambda=\frac{2}{3}k_2\left(Rc^2/GM\right)^5$  are independent of $\rho_s$; for incompressible matter, $k_2 = 3/4$ and $\Lambda = 1/(2C^5)$ as $C\to0$~\citep{Damour2009,Postnikov2010}. For a fixed $a$ the tidal deformability at maximum mass does not depend on $\rho_s$. The curve $\Lambda(M,\rho_{s1})$ can be obtained from $\Lambda(M,\rho_{s2})$ by rescaling $M$ by a factor $\sqrt{\rho_{s2}/\rho_{s1}}$. The same applies to the stellar radius $R$.

The above scaling relations remain quite accurate when a linear EOS for the core of compact star is matched to a low-density EOS near the nuclear saturation density, see~\citep{2017PhRvD..95h3014V} for the $a=1$ case.

\subsection{Importance of surface density jump matching conditions for quark stars} 

\begin{figure}[h]
    \centering
    \includegraphics[width=\columnwidth]{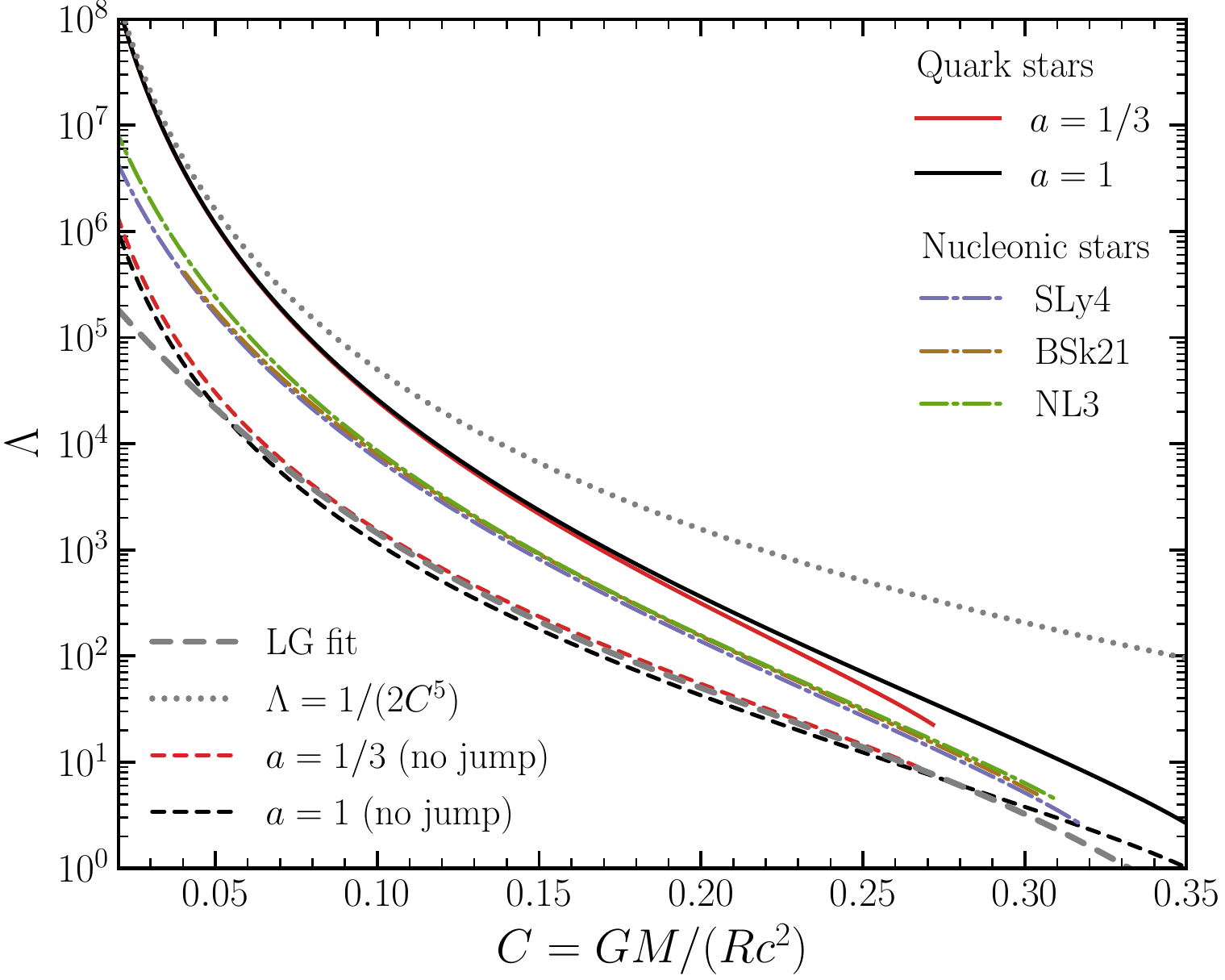} 
    \caption{$\Lambda(C)$ dependence with and without correct treatment of the surface density jump. Solid curves correspond to results with the correct treatment (see e.g. Table III in~\citep{daSilva}), while the dashed curves, denoted as ``no jump'', represent solutions without the surface density jump matching condition taken into account. For comparison, the ``LG fit'' from~\citep{LugonesG2025} (see their Fig. 6; here marked with a gray dashed curve), the incompressible matter limit $\Lambda = 1/(2C^5)$ for $C\to 0$ (dotted curve), and $\Lambda(C)$ relations for the nucleonic EOSs (SLy4~\citep{2001A&A...380..151D}, BSk21~\citep{BSk21} and NL3~\citep{NL3}, dashed dotted curves) are plotted.}
    \label{fig:LC}
\end{figure}

QSs exhibit a sharp density discontinuity at the surface; therefore the solution must respect the correct matching conditions~\citep{daSilva,2017PhRvD..95h3014V}, otherwise it will yield quantitatively incorrect results, e.g. $\Lambda(C)$ relations, as shown in Fig.~\ref{fig:LC} for selected QM and nucleonic EOSs. For self-bound bare QSs the energy density remains finite at the stellar surface, $\rho(R^-) = \rho_s \neq 0$.
The tidal deformation equation for $y$, see Eq.~\eqref{eq:scaling-y0.dim-less} for a dimensionless version, requires an additional matching condition at $r = R$ ~\citep{Damour2009,Postnikov2010,2017PhRvD..95h3014V},  
\begin{equation}
  y(R^+) = y(R^-) - \frac{4\pi R^3 \rho_s}{M}\,,
  \label{eq:surface_jump}
\end{equation}
see dimensionless version in Eq.~\eqref{eq:scaling-dy}. This term can significantly affect the resulting $\Lambda$ for a given compactness; Fig.~\ref{fig:LC} shows both the solutions obtained with the matching condition (Eq.~\ref{eq:surface_jump}) and those obtained without it, labelled ``no jump''. We also include the incompressible matter limit $\Lambda = 1/(2C^5)$, valid for $C\to 0$, see~\citep{Damour2009,Postnikov2010} and~\citep{2015PhRvD..91d4017C} for the expansion in $C$, as well as the $\Lambda(C)$ fit of~\citep{LugonesG2025}, marked as ``LG fit''. It lies close to our ``no jump'' curves rather than to the solutions that include the surface matching condition. The origin of the difference is not clear to us; it may reflect, e.g., the treatment of the stellar surface or the set of models entering the fit.

\subsection{Incompressible matter solution} 

Inverting the Eq.~\eqref{eq:minc} relation gives the central value $x_c$ as a function of $M$ and $\rho_s$ (see Sec.~23.7 of~\citep{Misner1973}), 
\begin{equation}   
x_c=\frac{1-(1-\gamma {M}^{2/3})^{1/2}}{3(1-\gamma {M}^{2/3})^{1/2}-1}\,,
\end{equation}
where $\gamma = \beta^{-2/3}$. Numerical values are $\beta=4.293{\rho^{-1/2}_{s,15}}$ and  $\gamma=0.379{\rho^{1/3}_{s,15}}$, with $\rho_{s, 15} = \rho_s/(10^{15}\,\text{g/cm}^3)$. 
Likewise, the $C$--$x_c$ relation is 
\begin{equation}
    x_c = \frac{1 - \sqrt{1 - 2C}}{3\sqrt{1-2C} -1}\quad\text{and}\quad C=\frac{2x_c(1+2x_c)}{(1+3x_c)^2}. 
    \label{eq:cxc}
\end{equation}

\subsection{SR templates informed by the low-mass limit}

To ensure the correct low-mass limit, we impose the asymptotic behaviour on the SR templates. 

Since $M$ and $M_{\rm inc}$ scale identically with $\rho_s$, the correction $\delta(x_c;a) = 1-M/M_{\rm inc}$ depends only on $x_c$ and $a$ and it has to vanish both for $x_c\to0$ and for $a\to\infty$. Its leading term follows from first-order Newtonian perturbation theory in $x_c/a$. Compared at the same $x_c$, a QS has a higher central density, $\rho_c=\rho_s/(1-x_c/a)$, and hence a higher central pressure, $p_c=x_c\rho_c c^2$. Since the incompressible star with the same central pressure has $x_c'=p_c/(\rho_s c^2)=x_c/(1-x_c/a)$ and $M_{\rm inc}\propto x_c^{3/2}$ at low $x_c$, its mass exceeds $M_{\rm inc}(x_c)$ by a factor $(1-x_c/a)^{-3/2}\simeq1+3x_c/(2a)$. Relative to this reference star, the density excess $\rho-\rho_s=p/(ac^2)$, concentrated towards the centre, strengthens gravity and reduces the radius by a factor $1-3x_c/(5a)$; this outweighs the added mass, so that the mass decreases by a factor $1-7x_c/(5a)$. Together, $M/M_{\rm inc}\simeq(1+3x_c/(2a))(1-7x_c/(5a))\simeq1+x_c/(10a)$, i.e. $\delta=-x_c/(10a)+\mathcal{O}(x_c^2)$.

Therefore, we propose Eq.~\eqref{eq:mass_sr_template} as the template for $M$, with $\mu_1=0.1$, and the function $g_M$ determined by SR, and by construction remaining bounded for $a\to\infty$. The expansion variable $x_c/a$ remains below unity along the whole stable sequence, since $x_c/a\le x_{c,\max}/a\simeq0.67\,a^{-1/6}$ (Eq.~\ref{eq:xcmax}).

The function $g_M(x_c;a)$ found in the SR search is
\begin{equation}
    \begin{aligned}
    g_M &= \mu_2 - \mu_3\,x_c + \mu_4\,a^{-1} - \mu_5\,a^{-2}\\
    &+ \mu_6\,x_c^{3}\bigl(x_c + \mu_7\bigr)\,a^{-5},
    \end{aligned}
    \label{eq:sr_gm}
\end{equation}
with $\mu_2=0.76798$, $\mu_3=0.82805$, $\mu_4=0.13200$, $\mu_5=0.0083967$, $\mu_6=0.21975$, and $\mu_7=0.018877$.

Since $\Lambda(x_c;a)$ is independent of $\rho_s$, its template must reduce to Eq.~\eqref{eq:lambda-xc} for $x_c\to0$ and to the incompressible result for $a\to\infty$, with compressibility corrections entering at first order through $x_c/a$. 
 \begin{figure}[t]
    \centering
    \includegraphics[width=\columnwidth]{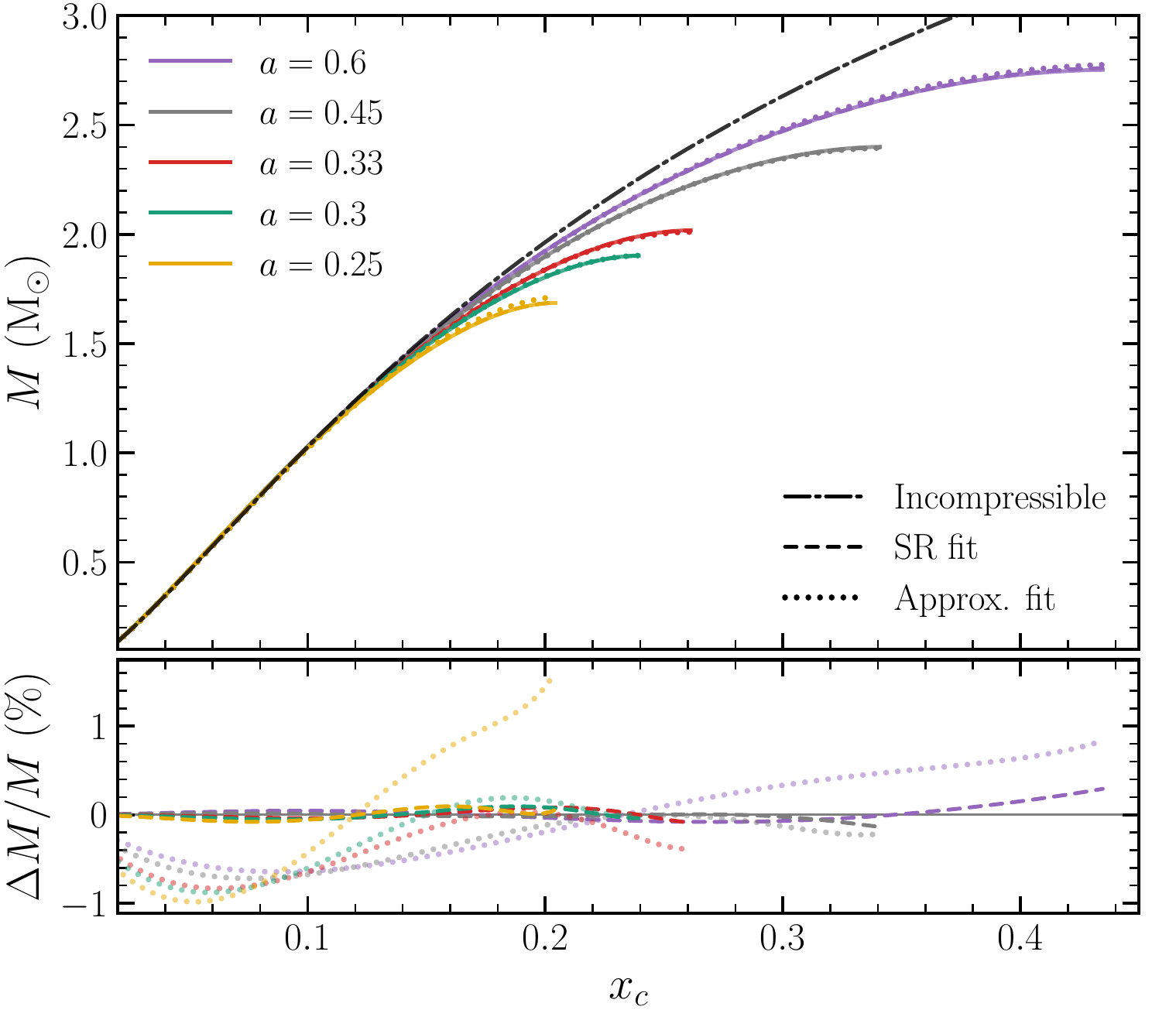}
    \caption{Comparison of $M(x_c;a,\rho_s)$ approximations for $\rho_s = 4\cdot 10^{14}\ \mathrm{g/cm}^3$. \textit{Top panel}: solid curves show the TOV solutions $M(x_c;a)$, dotted curves show the approximate fits from Eqs.~\eqref{eq:minc}, \eqref{eq:mass_approx}, and \eqref{eq:delta-M}, and dashed curves show the SR fit of Eqs.~\eqref{eq:mass_sr_template} and \eqref{eq:sr_gm}, for different values of the parameter $a$. The dash-dotted black curve is the incompressible-matter solution of Eq.~\eqref{eq:minc}. \textit{Bottom panel}: residuals relative to the true $M(x_c;a)$ values for Eq.~\eqref{eq:delta-M} (dotted curves) and Eq.~\eqref{eq:mass_sr_template} (dashed curves).}
    \label{fig:fits-mass-x}
\end{figure}
The proposed template for $\Lambda$ is Eq.~\eqref{eq:lambda_sr_template}. The $\lambda_0$ coefficient follows from the expansion $2C^5\Lambda = 1-40C/7+\mathcal{O}(C^2)$ for incompressible stars~\citep{2015PhRvD..91d4017C} combined with Eq.~\eqref{eq:cxc}; it yields $\lambda_0 = 60/(7\ln10)\simeq3.722$. The $\lambda_1$ ``first-order compressibility'' coefficient was obtained from TOV solutions for small $x_c$, resulting in $\lambda_1\simeq-0.558\simeq -9/(7\ln10)$ for all $a$. The function $g_\Lambda$ is then determined by SR and constrained to remain bounded for $a\to\infty$, and exact to first order in $x_c$.

The function $g_\Lambda(x_c;a)$ found in the SR search is
\begin{equation}
  \begin{aligned}
  g_\Lambda &= 2x_c - a^{-1} - \lambda_2
    - \lambda_3\bigl(\lambda_4 - a^{-1}\bigr)^2\\
  &+ \Bigl[\Bigl(a^{-1} - \frac{x_c}{a} - \lambda_5\Bigr)
    \Bigl(\Bigl(\lambda_6 - \frac{x_c}{a}\Bigr)^4
    - \lambda_7\Bigr)\Bigr]^2,
  \end{aligned}
  \label{eq:sr_gl}
\end{equation}
with $\lambda_2=1.12556$, $\lambda_3=0.455112$, $\lambda_4=2.63726$, $\lambda_5=1.68673$,
$\lambda_6=0.123353$, and $\lambda_7=0.450855$.

\subsection{Symbolic regression implementation setup} 
We use the \texttt{PySR} package~\citep{pysr-paper} that combines the \texttt{Julia}~\citep{bezanson2017julia} SR implementation \texttt{SymbolicRegression.jl} with \texttt{Python}~\citep{python}. \texttt{PySR} employs a genetic algorithm with symbolic expression trees, using unary and binary operators alongside user-defined operators and templates to evolve best-fit expressions. In this work, we use physically informed templates in which the analytically known terms are fixed, and SR searches only for the remaining function: $g_M$ in Eq.~\eqref{eq:mass_sr_template}, with $\mu_1=0.1$ fixed, and $g_\Lambda$ in Eq.~\eqref{eq:lambda_sr_template}, with $\lambda_0$ and $\lambda_1$ fixed. The inputs are $x_c$ and $1/a$, so that the dependence on $a$ enters only through inverse powers of $a$, and both fits reduce to the incompressible solution as $a\to\infty$. 
\begin{figure}[t]
    \centering
    \includegraphics[width=\columnwidth]{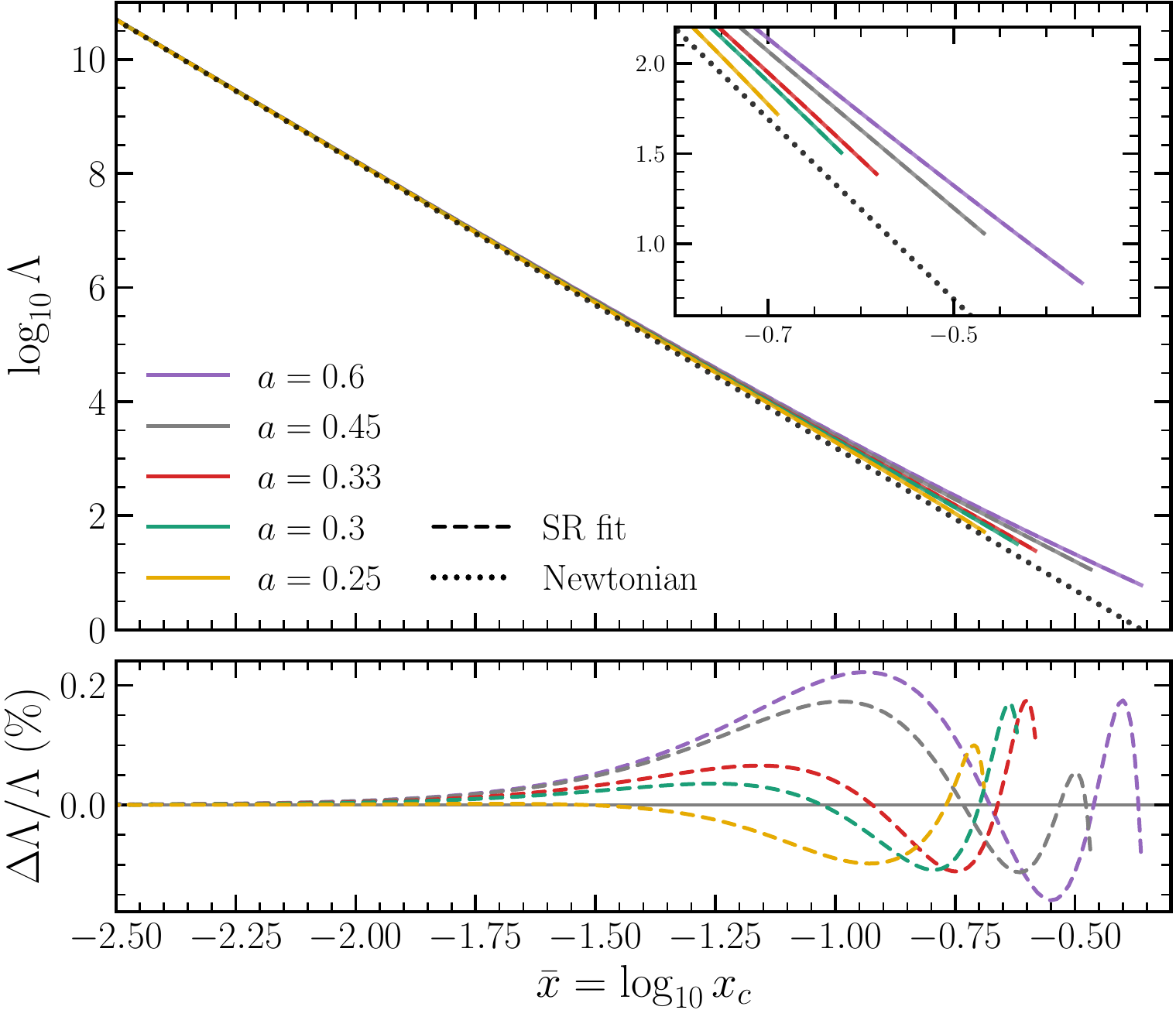}
    \caption{Comparison of $\Lambda(x_c;a)$ approximations. \textit{Top panel}: solid curves show the true $\Lambda(x_c;a)$ values, and dashed curves show the SR fit of Eqs.~\eqref{eq:lambda_sr_template} and \eqref{eq:sr_gl}. The black dotted curve shows Eq.~\eqref{eq:lambda-xc}. \textit{Bottom panel}: residuals relative to the true $\Lambda(x_c;a)$ values for Eq.~\eqref{eq:lambda_sr_template} (dashed curves).}
    \label{fig:fits-lambda-x}
\end{figure}
The training and test data for the SR are solutions of the TOV equations for the EOS of Eq.~\eqref{eq:EOS}, with central pressures from $p_c/c^2 = 10^{12}\,\mathrm{g/cm^3}$ up to the value corresponding to $M_{\rm max}$. Because the mass scales with $\rho_s$ while the tidal deformability is independent of it, we construct two datasets. Dataset A contains solutions for a fixed $\rho_s = 4\cdot10^{14}\,\mathrm{g/cm^3}$ and $a$ ranging from 0.10 to 0.60 in steps of 0.005. We split it into training and test subsets in an 85:15 ratio by TOV sequence; i.e., we hold out 15\% of the $a$ values. Each sequence contains about 100-115 stable configurations, all of which we use, giving 9317 training points in total. Dataset B, used only for testing, contains TOV sequences in which both $a$ and $\rho_s$ vary, with $\rho_s \in [3, 5]\cdot10^{14}\,\mathrm{g/cm^3}$ in steps of $0.05\cdot10^{14}\,\mathrm{g/cm^3}$ and $a \in [0.10, 0.80]$ in steps of 0.05. Since it extends beyond the range of $\rho_s$ and $a$ used in training, dataset B tests the extrapolation capabilities of the fits.

We use the binary operators $+$, $-$, and $\times$, and the unary operators square and cube. Excluding division ensures that $a$ can appear only through non-negative powers of $1/a$. For the mass, we minimise a weighted least-squares (L2) loss on $\delta_M = 1 - M/M_{\rm inc}$ with weights $(1-\delta_M)^{-2}$, which makes it the squared relative error in $M$; for the tidal deformability, we minimise the L2 loss on $\log_{10}\Lambda$. From the Pareto front of each search, we select the simplest expression beyond which the maximum relative error on the data no longer decreases significantly.

On dataset A, the SR mass fit, Eqs.~\eqref{eq:mass_sr_template} and \eqref{eq:sr_gm}, reaches a root-mean-square (RMS) relative error in $M$ of $4.5\cdot10^{-4}$ and a maximum relative error of $3.5\cdot10^{-3}$ on the training subset, and $3.3\cdot10^{-4}$ and $1.8\cdot10^{-3}$, respectively, on the test subset. After rescaling the mass with $\rho_s$ using the scaling relation, it reaches an RMS relative error of $1.4\cdot10^{-3}$ and a maximum relative error of $1.9\cdot10^{-2}$ on dataset B. The SR fit for the tidal deformability, Eqs.~\eqref{eq:lambda_sr_template} and \eqref{eq:sr_gl}, reaches an RMS relative error in $\Lambda$ of $8.4\cdot10^{-4}$ and a maximum relative error of $5.6\cdot10^{-3}$ on the training subset of dataset A, and $8.5\cdot10^{-4}$ and $2.9\cdot10^{-3}$, respectively, on its test subset; on dataset B, it reaches $2.1\cdot10^{-3}$ and $2.3\cdot10^{-2}$.

Results for Eqs.~\eqref{eq:mass_sr_template} and \eqref{eq:lambda_sr_template} and their deviations from the ground-truth values are shown in Figs.~\ref{fig:fits-mass-x} and \ref{fig:fits-lambda-x}.

\subsection{Parameter estimation of GW signals}

\begin{figure}[h]
    \centering    
    \includegraphics[width=\columnwidth]{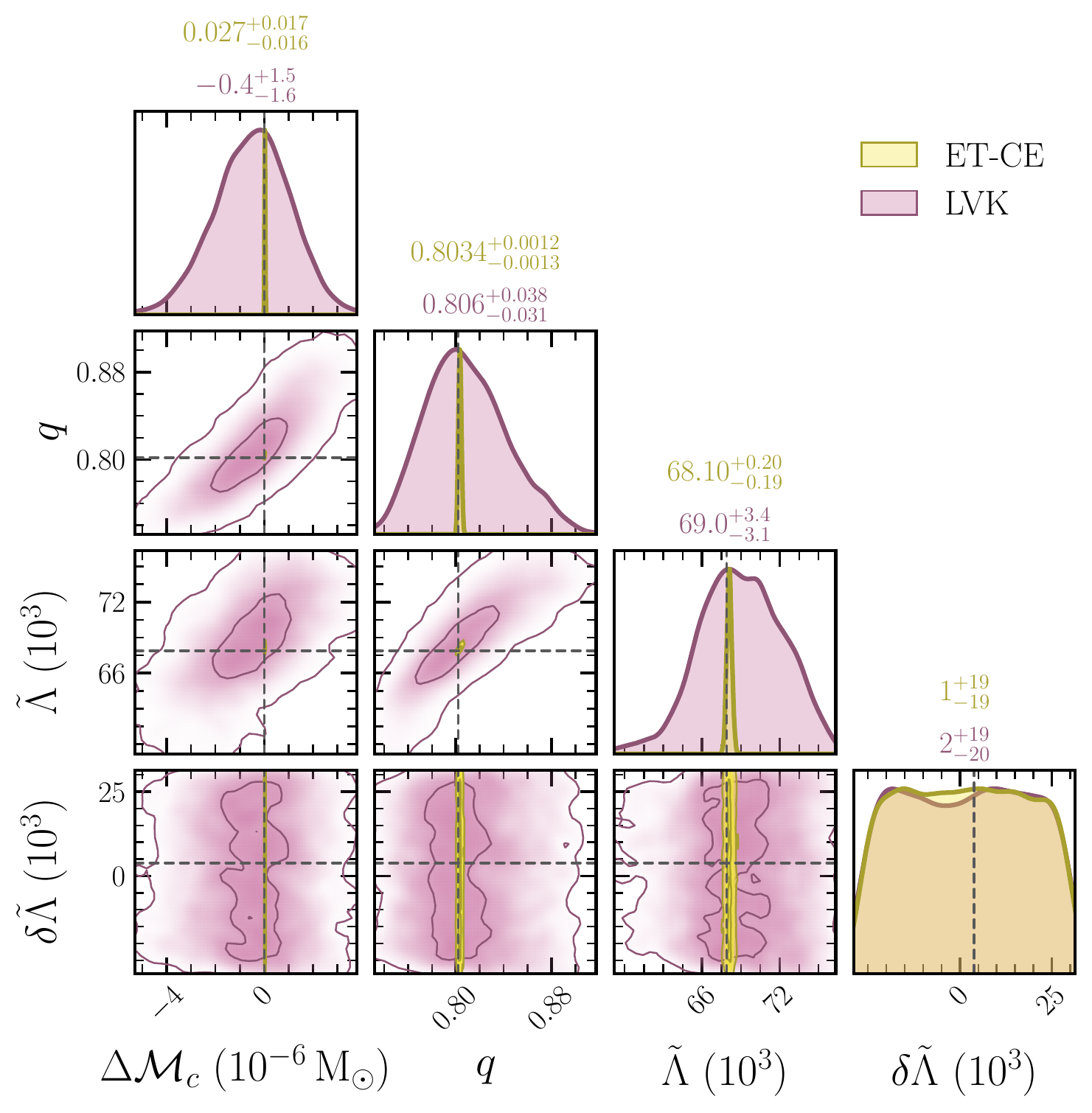}
    \caption{Posterior distributions from the Bayesian analysis of the QS low-mass event, with $(M_1, M_2) = (0.5, 0.4)\,M_\odot$ and $(\Lambda_1, \Lambda_2) = (4.55 \cdot 10^{4}, 1.07\cdot10^{5})$, in the ET-CE and LVK networks. The two-dimensional panels show the $1\sigma$, $3\sigma$ contour lines and density within 3$\sigma$, and the one-dimensional histogram labels show the $1\sigma$ uncertainties. Grey dashed lines mark the injected values.}
    \label{fig:low-mass-pe}
\end{figure}
\begin{figure}[t]
    \centering    
    \includegraphics[width=\columnwidth]{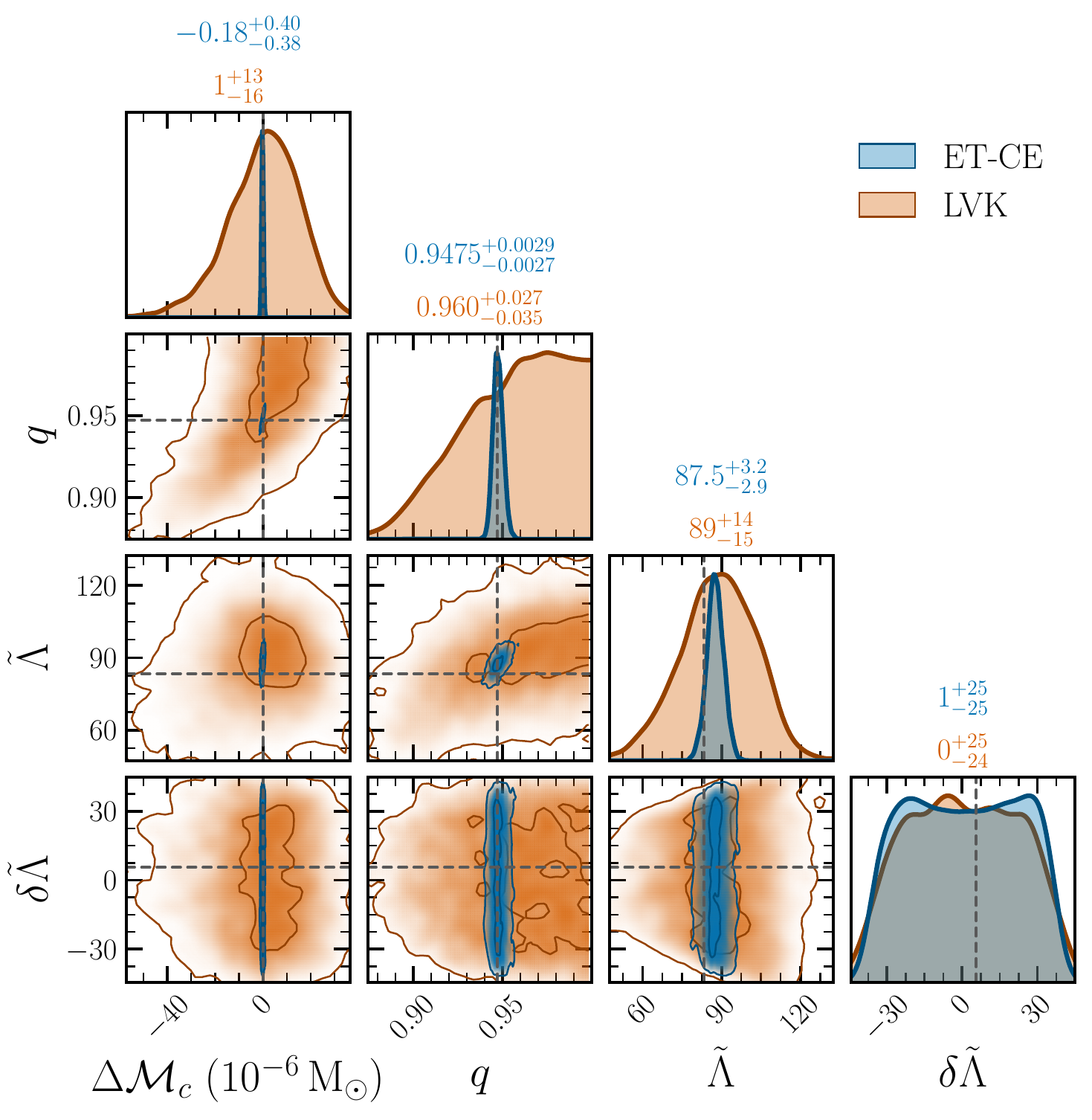}
    \caption{Same as Fig.~\ref{fig:low-mass-pe}, but for the high-mass event, with $(M_1, M_2) = (1.9, 1.8)\,M_\odot$ and $(\Lambda_1, \Lambda_2) = (65.55, 104.15)$.}
    \label{fig:high-mass-pe}
\end{figure}

For our software injections PE, we choose an optimistic sky location that maximises each network's sensitivity at $t_{\mathrm{GPS}} = 1955786400.0\,\mathrm{s}$, and recover only the intrinsic parameters (masses and tidal deformabilities), along with the phase constant and merger time. We set the lower frequency cutoff $f_{\rm low} = 5\,{\rm Hz}$ for ET-CE network and $f_{\rm low} = 10\,{\rm Hz}$ for the LVK network; the higher frequency cutoff is set to $f_{\rm high} = 2048\,{\rm Hz}$ for both networks. The frequency limits are applied to both the injected waveform, noise and likelihood calculations. With these choices, the network signal-to-noise ratios (SNRs) of the low- and high-mass events are 220.54 and 710.96, respectively, for the ET-CE network, and 16.80 and 53.55 for the LVK network.

Since solving the TOV equations provides source-frame masses and tidal deformabilities, we create the injections using exactly the following source-frame parameters: $(M_1, M_2) = (0.501723, 0.402338)\,M_\odot$ and $(\Lambda_1, \Lambda_2) = (45544.1, 106555)$ for the low-mass binary, and $(M_1, M_2) = (1.90037, 1.80006)\,M_\odot$ and $(\Lambda_1, \Lambda_2) = (65.5479, 104.152)$ for the high-mass binary.

All priors span the full parameter space of a standard PE analysis, except for the chirp mass and the spins (set to zero). In next-generation detectors, the chirp mass is resolved accurately, and a search over a large prior volume would be computationally expensive. Because the SNRs are relatively high, the mass estimates from a preliminary search lie near the global maxima, so we restrict the chirp-mass prior to a smaller region. Figures~\ref{fig:low-mass-pe} and \ref{fig:high-mass-pe} show the PE results for the low- and high-mass events with the chirp mass in the detector frame, respectively, in both networks.
\begin{figure}[tbp]
    \centering    
    \includegraphics[width=\columnwidth]{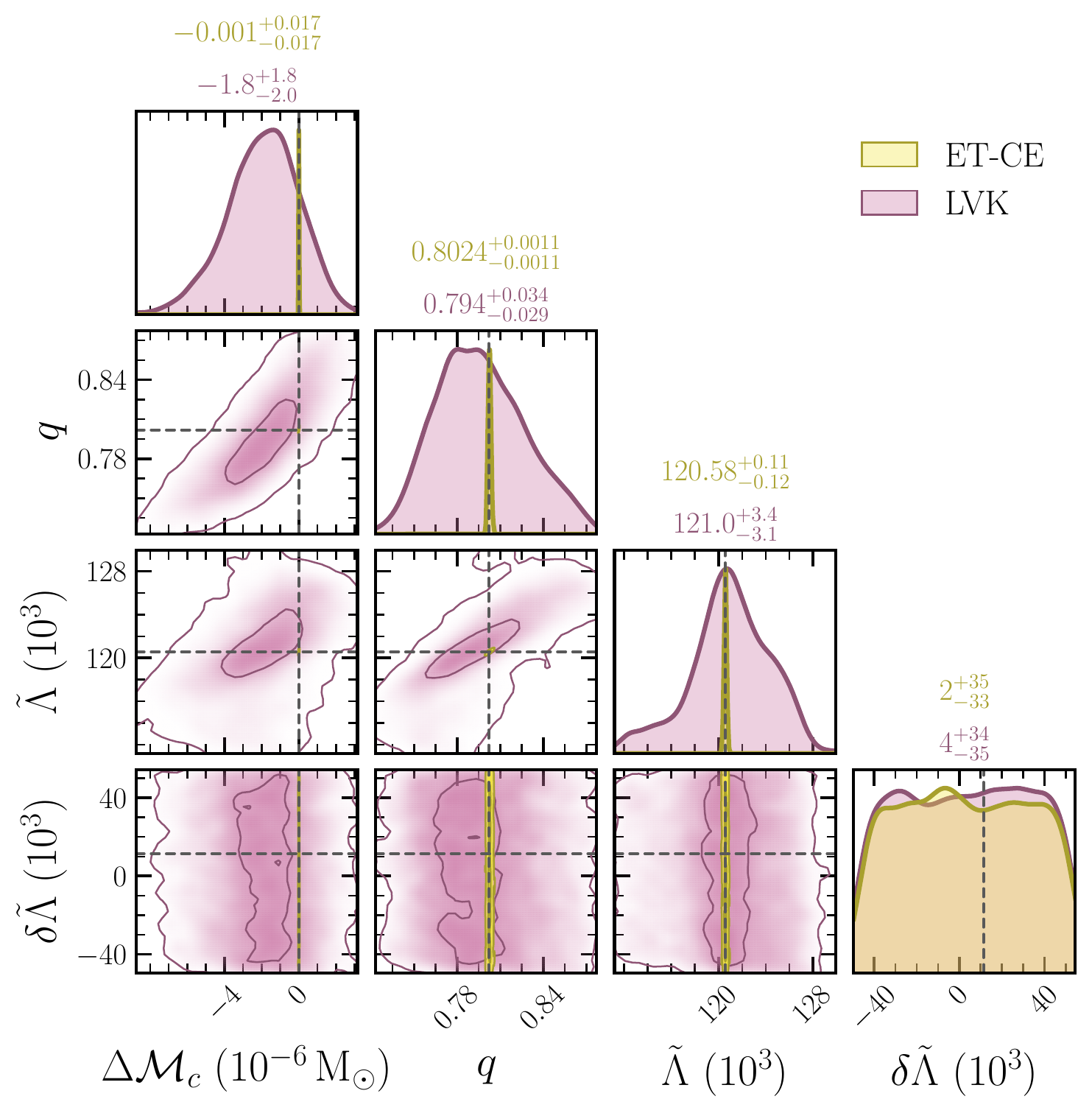}
    \caption{Posterior distributions from the Bayesian analysis of the nucleonic SLy4 low-mass event, with $(M_1, M_2)\simeq(0.5, 0.4)\,M_\odot$ and $(\Lambda_1,\Lambda_2)\simeq(7.31\cdot10^4, 2.05\cdot10^5)$, in the ET-CE and LVK networks. The two-dimensional panels show the $1\sigma$, $3\sigma$ contour lines and density within 3$\sigma$, and the one-dimensional histogram labels show the $1\sigma$ uncertainties. Grey dashed lines mark the injected values.}
    \label{fig:low-mass-pe-sly4}
\end{figure}
\begin{figure}[tbp]
    \centering    
    \includegraphics[width=\columnwidth]{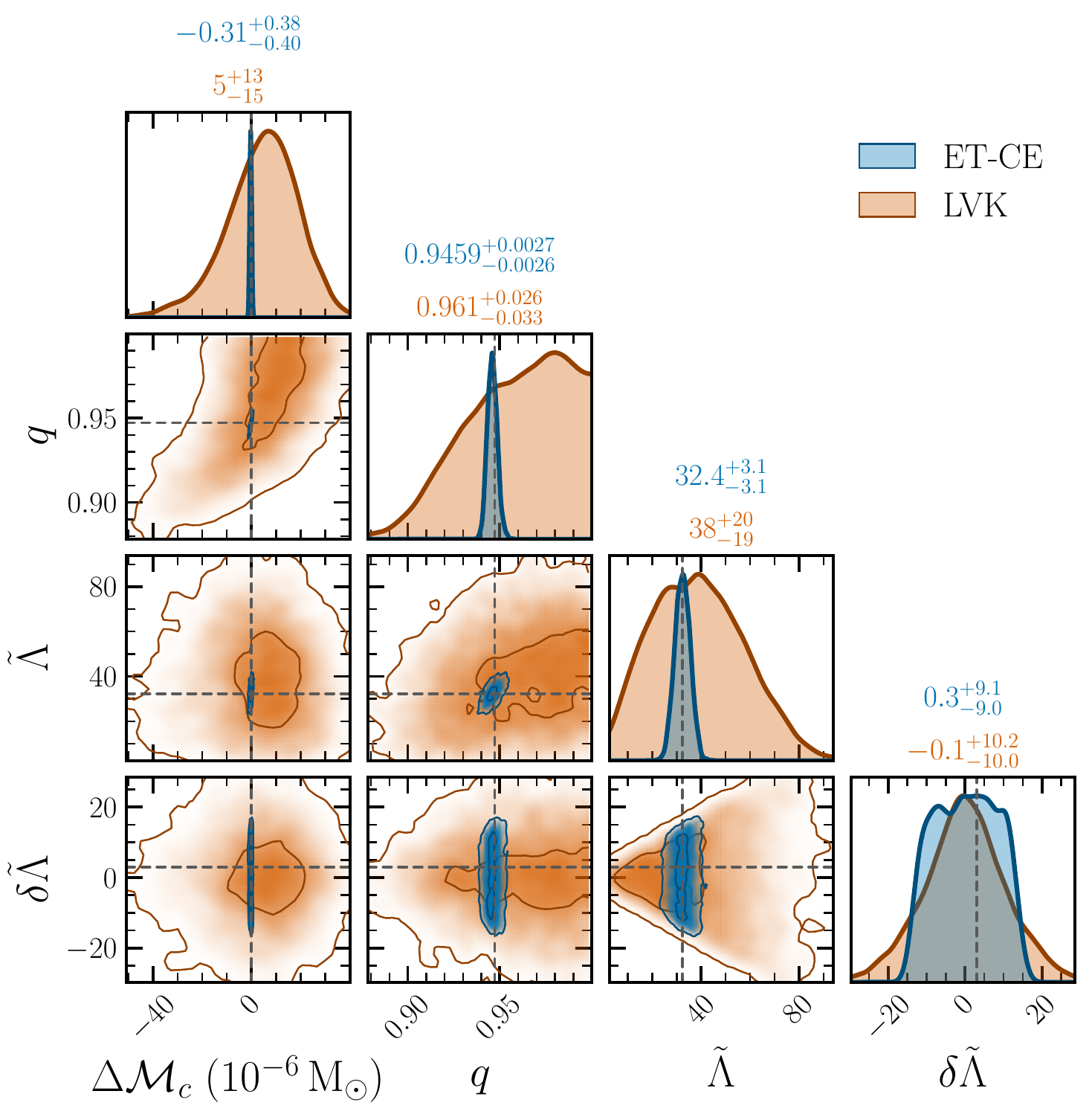}
    \caption{Same as Fig.~\ref{fig:low-mass-pe-sly4}, but for the high-mass event, with $(M_1, M_2)\simeq(1.9, 1.8)\,M_\odot$ and $(\Lambda_1,\Lambda_2)\simeq(23.61, 42.51)$.}
    \label{fig:high-mass-pe-sly4}
\end{figure}
For the nucleonic SLy4 EOS~\citep{2001A&A...380..151D} binaries the injected tidal deformabilities are $(\Lambda_1, \Lambda_2)\simeq(73059.1, 204892)$ and $(\Lambda_1, \Lambda_2)\simeq(23.61, 42.51)$ for the same masses as in the QS case. Figures~\ref{fig:low-mass-pe-sly4} and \ref{fig:high-mass-pe-sly4} show the PE results for low- and high-mass NS events.

\subsection{Consistency check of the QM EOS for the SLy4 EOS events}

\begin{figure}[tbp]
    \centering    
    \includegraphics[width=\columnwidth]{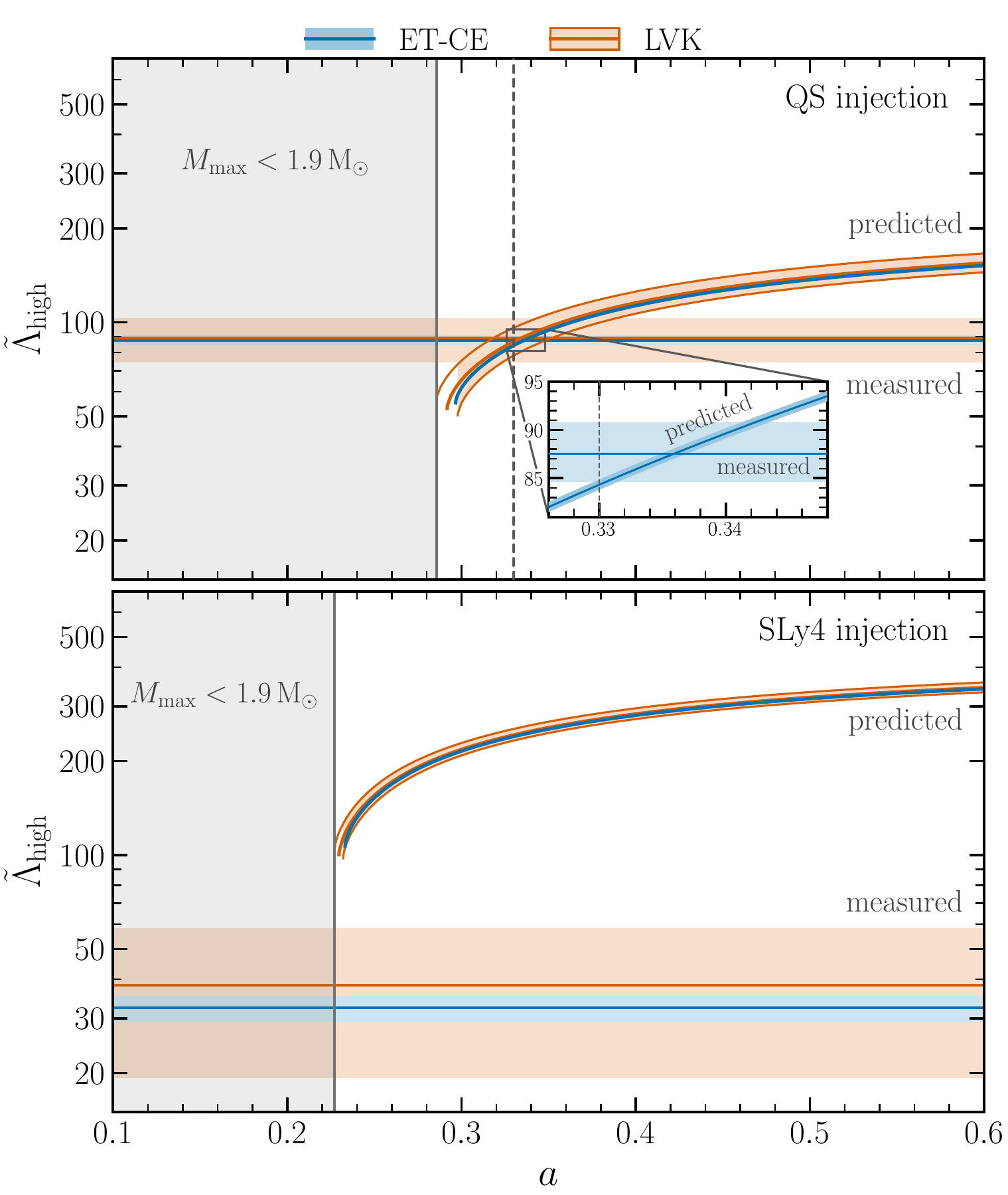}
    \caption{Consistency check of the QS EOS (top panel) and nucleonic SLy4 EOS (bottom panel), with $1\sigma$ shaded regions for both predicted and actual measured $\tilde{\Lambda}_{\rm high}$. Vertical dashed line in the top panel denotes the ground-truth value of $a$. The QS predictions are consistent with the injection; by contrast, nucleonic SLy4 injections fail to match the QS EOS predictions.}
    \label{fig:sly4_check}
\end{figure}

\begin{figure}[tbp]
    \centering    
    \includegraphics[width=\columnwidth]{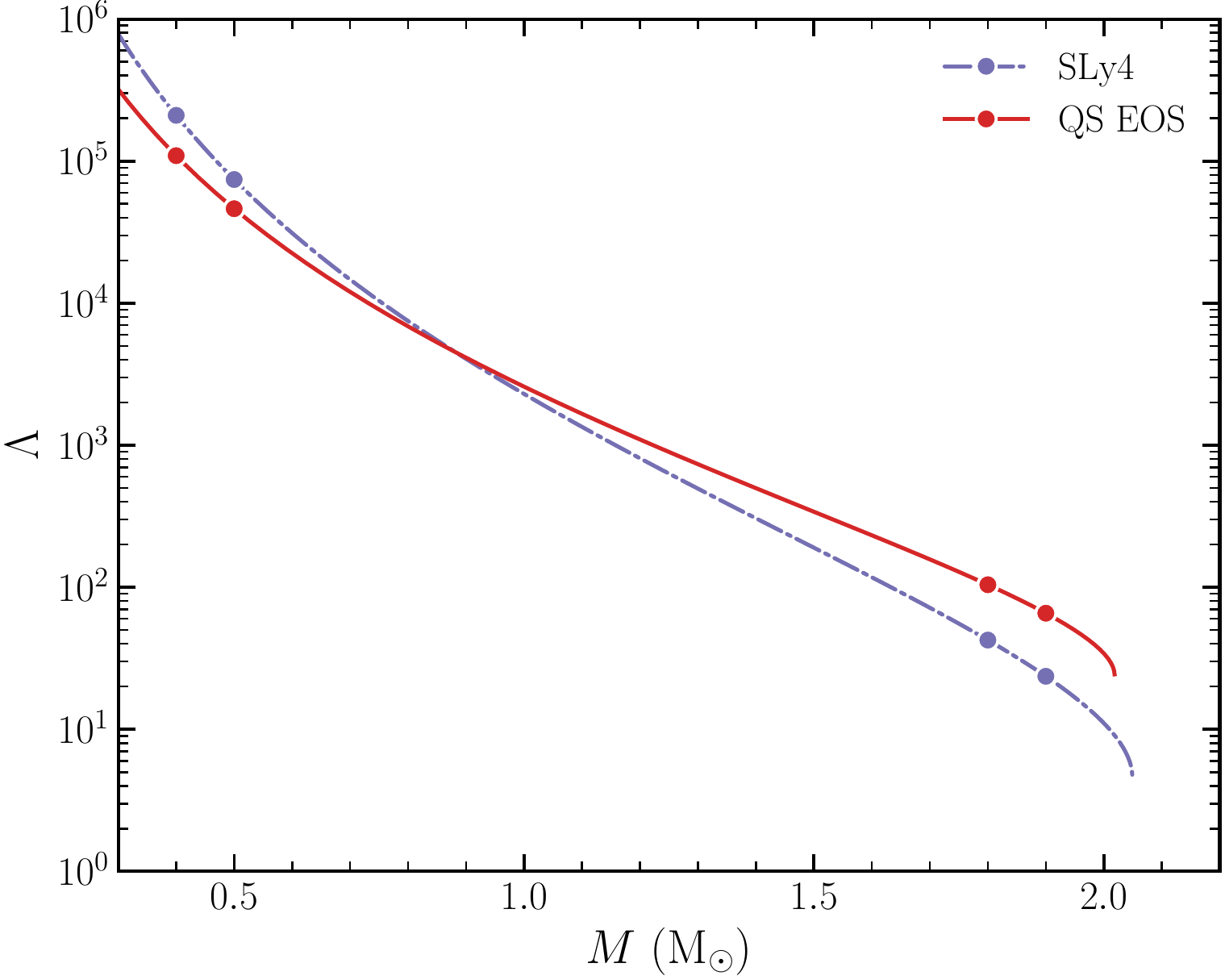}
    \caption{A comparison between $\Lambda(M)$ for a SLy4 EOS NS and a QS with $a=0.33$ and $\rho_s=4\cdot10^{14}\,\mathrm{g/cm}^3$, see Eq.~\eqref{eq:EOS}. Dots mark low- and high-mass binary components discussed in the text.}
    \label{fig:lambda_mass_sly4_qs}
\end{figure}

Figure~\ref{fig:sly4_check} illustrates the consistency test in a form independent of the prior on $a$.  For each trial value of $a$, the QS model has a single free parameter, $\rho_s$, which is fixed by requiring the model to reproduce the measured tidal deformability of the low-mass binary, $\tilde\Lambda_{\rm low}$. Since $\Lambda(x_c;a)$ is independent of $\rho_s$ while $M\propto\rho_s^{-1/2}$ at fixed $x_c$, combining Eqs.~\eqref{eq:minc} and~\eqref{eq:lambda-xc} gives $\Lambda\propto M^{-10/3}\rho_s^{-5/3}$ at fixed mass for low-mass QSs; the solution $\rho_s^*(a)$ is therefore unique and traces the low-mass band of Fig.~\ref{fig:rho-a-contour}. With $(a,\rho_s^*)$ the EOS is fully specified, and the model predicts, without further freedom, the tidal deformability of the high-mass binary, $\tilde\Lambda_{\rm high}^{\rm pred}(a)$; propagating the $1\sigma$ uncertainty of $\tilde\Lambda_{\rm low}$ gives the shaded band, and for small $a$ no prediction exists, because $M_{\rm max}(a,\rho_s^*)<1.9\,M_\odot$. The prediction is then compared with the measured $\tilde\Lambda_{\rm high}$. For the QS injection, the curve enters the measured strip at $a\simeq0.336$ for ET-CE, reproducing geometrically the joint result, $a=0.336^{+0.010}_{-0.009}$. 
For the SLy4 injection, the curve never reaches the measured value: for
every $a$ that allows a $1.9\,M_\odot$ QS, the prediction exceeds the
measured median by a factor of $\approx3$, so that no linear QM EOS accommodates both events, because the SLy4 star has the larger $\Lambda$ at low mass but the smaller $\Lambda$ at high mass, as shown in Fig.~\ref{fig:lambda_mass_sly4_qs}. Reproducing its low-mass $\tilde\Lambda$ requires $\rho_s\simeq3\cdot10^{14}\,\mathrm{g/cm^3}$, which makes a $1.9\,M_\odot$ QS much less compact, and hence more deformable, than the SLy4 star.

\newpage
\end{document}